\documentclass{article}

\usepackage[T1]{fontenc}
\usepackage{microtype}
\usepackage{graphicx}
\usepackage{booktabs}
\usepackage{amsmath,amssymb,amsthm,mathtools}
\usepackage{enumitem}
\usepackage{hyperref}

\usepackage[preprint]{icml2026}
\makeatletter
\renewcommand{\ICML@preprint}{\textit{Preprint.}}
\makeatother
\hypersetup{
  pdftitle={Obligo: Serving Hybrid LLM Agents via Recovery Obligations},
  pdfsubject={Preprint}
}

\newtheorem{proposition}{Proposition}
\theoremstyle{definition}

\newcommand{\sys}{Obligo}
\newcommand{\Bpool}{B_{\mathrm{pool}}}
\newcommand{\Wdoor}{W_{\mathrm{door}}}
\newcommand{\Dexec}{D_{\mathrm{exec}}}
\newcommand{\nsoft}{n_{\mathrm{soft}}}
\newcommand{\pdiv}{\hat{p}_{\mathrm{div}}}

\icmltitlerunning{Obligo: Serving Hybrid LLM Agents via Recovery Obligations}

\begin{document}

\twocolumn[
\icmltitle{Obligo: Serving Hybrid LLM Agents via Recovery Obligations}

\begin{icmlauthorlist}
\icmlauthor{Shanfeng Huang}{baidu}
\icmlauthor{Zhou Fang}{baidu}
\icmlauthor{Song Xiao}{baidu}
\icmlauthor{Hai Du}{baidu}
\end{icmlauthorlist}

\icmlaffiliation{baidu}{Baidu Inc}
\icmlcorrespondingauthor{Shanfeng Huang}{\mbox{huangshanfeng@baidu.com}}
\icmlcorrespondingauthor{Zhou Fang}{\mbox{fangzhou07@baidu.com}}
\icmlcorrespondingauthor{Song Xiao}{\mbox{xiaosong@baidu.com}}
\icmlcorrespondingauthor{Hai Du}{\mbox{duhai02@baidu.com}}

\icmlkeywords{Hybrid Language Models, Prefix Caching, Agentic Serving, Admission Control, State Space Models}

\vskip 0.3in
]

\printAffiliationsAndNotice{}

\begin{abstract}
Serving multi-turn agents on hybrid language models requires both attention KV pages and a matching recurrent checkpoint to reuse a prefix. Physical cache occupancy can mislead admission control in two directions: eviction during tool waits frees pages that returning sessions will need again, while context edits can leave obsolete suffixes in memory. We present \sys{}, which bases admission on each session's \emph{recovery obligation}---the pages needed to restore its retained prefix. A persistent ledger counts these pages even after eviction, while an asymmetric shield prioritizes returning turns with high prefix reuse and lets them reclaim otherwise protected pages. \sys{} uses recent message ranks to predict where the next prompt will diverge; capturing a checkpoint before this boundary lets \sys{} trim the suffix, reduce the obligation, and admit more sessions. On Qwen3.5 and Nemotron-H with tool waits, \sys{} improves mean peak online goodput by $14\text{--}31\%$ over FlashStates under the same admission policy. Under workload shifts, \sys{} raises standard Session-SLO attainment by $11.8\text{--}29.3$ percentage points over external systems and, without retuning, outperforms the best fixed concurrency limit on the same backend by $5.3$ points under standard targets and $8.1$ points under strict targets. On live $\tau^2$-Bench Retail tasks with rolling edits, fork capture cuts coupled recovery loss by $60\%$ and wall time by $15\%$ relative to tail-only checkpointing at comparable task rewards.
\end{abstract}

\section{Introduction}
\label{sec:intro}

\begin{figure*}[t]
\centering
\includegraphics[width=\textwidth]{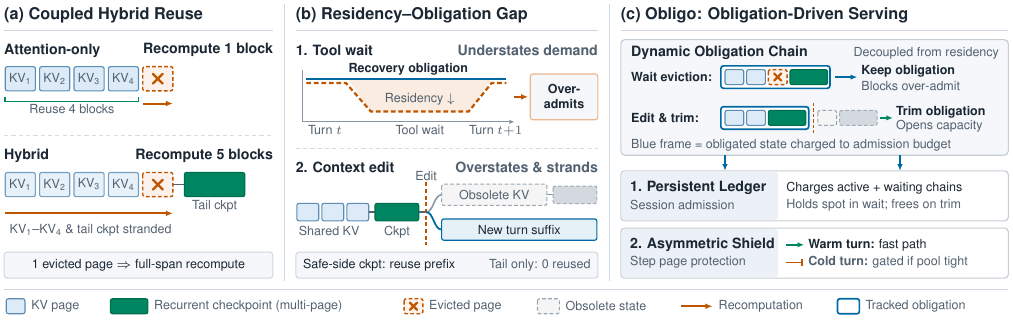}
\vspace{-0.16in}
\caption{\textbf{Physical cache residency misstates future recovery demand in hybrid agent serving.} \textbf{(a)} Losing one tail page in an attention-only cache costs one block, whereas the same eviction in a hybrid model strands all surviving KV pages and the tail checkpoint when no earlier checkpoint exists, forcing full-prefix recomputation. \textbf{(b)} Tool-wait evictions lower residency while obligations persist, triggering over-admission; context edits leave cached obsolete suffixes while tail-only checkpoints fail to recover shared prefixes without a safe-side checkpoint before the edit. \textbf{(c)} \sys{} governs session admission, warm/cold page protection, and suffix trimming around each session's dynamic obligation chain.}
\label{fig:overview}
\vspace{-0.11in}
\end{figure*}

Multi-turn agents repeatedly process long, overlapping contexts as they alternate between model inference and external tool calls \citep{yang2024sweagent,wang2025openhands}. Efficient prefix reuse is therefore critical to reducing computation and latency. Hybrid language models such as Qwen3.5 \citep{qwen35} and Nemotron-H \citep{nvidia2025nemotronnano2} reduce KV cache memory by interleaving a small number of full-attention (FA) layers with constant-state recurrent layers such as Gated DeltaNet \citep{yang2025gdn} and Mamba-2 \citep{dao2024mamba2}. This memory efficiency, however, comes with a stricter requirement for prefix reuse. Unlike attention-only models, hybrid models require both the FA KV pages covering a prefix and a matching recurrent checkpoint at its boundary (Figure~\ref{fig:overview}a). Losing either can force recomputation of an otherwise reusable prefix. Simply storing more checkpoints is expensive: on Nemotron-H, a single recurrent checkpoint occupies as much memory as the attention KV cache for $9{,}184$ tokens.

Existing approaches largely address checkpoint management and agent scheduling in isolation. Hybrid caches such as Marconi \citep{pan2025marconi} and HiState \citep{pan2026histate} optimize state retention, and FlashStates \citep{li2026flashstates} groups each recurrent checkpoint with its supporting KV pages for cache admission and eviction. Agent schedulers such as CONCUR \citep{chen2026concur} and ThunderAgent \citep{kang2026thunderagent} determine how many sessions to serve concurrently. Even with a cache that manages complete recovery units, the scheduler must decide how much memory to budget for a session whose next request has yet to arrive.

Physical cache occupancy can misstate this demand in either direction (Figure~\ref{fig:overview}b). Eviction during a tool wait frees pages that a session will need again upon return, potentially causing over-admission. Conversely, a context edit can leave an obsolete suffix in memory even when only the preceding prefix remains reusable. The pages needed to restore a session's retained prefix define its \emph{recovery obligation}; we call the discrepancy between this obligation and the pages in memory the \emph{residency--obligation gap}.

\textbf{Eviction leaves a session's recovery obligation intact. Trimming the retained prefix reduces it.} This distinction lets a serving system control concurrency by choosing how much state to retain per session. Turning this principle into a serving policy raises three challenges.

\textbf{First, eviction costs are amplified.} An attention-only model that loses its last KV page recomputes one block, whereas losing that same page (or any page of the tail recurrent checkpoint) can force a hybrid model to recompute the entire prefix if no earlier checkpoint survives (Figure~\ref{fig:overview}a).

\textbf{Second, a higher cache hit rate does not guarantee better serving performance.} Restricting concurrency can preserve more cached state while delaying other sessions. On OpenHands with tool waits, Gateway Budgeter \citep{huang2026bursts} achieves a higher prefix hit rate than \sys{} ($92.4\%$ vs.\ $84.9\%$; \S\ref{sec:closed}) yet takes $54.7\%$ longer to finish.

\textbf{Third, checkpoint placement errors have asymmetric costs.} A checkpoint placed before an edit boundary remains usable, requiring recomputation only of the intervening tokens. A checkpoint placed even one token beyond the boundary becomes unusable and, without an earlier checkpoint, can cost the entire shared prefix. Minimizing prediction error is therefore not equivalent to minimizing recovery cost.

We present \sys{}, a tuning-free serving framework that records each session's selected KV pages and recurrent checkpoints in a \emph{dynamic obligation chain} (Figure~\ref{fig:overview}c). A \emph{persistent ledger} counts these obligations across tool waits so that evicting a waiting session's pages does not by itself open capacity for new arrivals.

The ledger governs admission, yet returning turns still compete for physical pages. Because returning turns with substantial prefix reuse require far fewer new pages than low-reuse turns, \sys{} prioritizes high-reuse turns and lets them reclaim pages that its \emph{asymmetric shield} protects from low-reuse turns and new sessions. On Gated DeltaNet backends, \sys{} further predicts edit boundaries from a quantile of recent message ranks; this \emph{safe-side fork capture} favors earlier checkpoint positions and, once recurring edits are confirmed, trims the chain to an interior checkpoint to immediately lower the session's admission charge.

We evaluate \sys{} on Qwen3.5 and Nemotron-H with a single admission configuration. Across three workloads with tool waits, \sys{} reduces makespan by $3.5\text{--}18.2\%$ relative to the fastest external baseline on each workload. When workloads shift on a single server, tightening latency targets changes the best fixed limit from $20$ sessions to $12$, whereas \sys{} leads at both targets without retuning. On live $\tau^2$-Bench tasks, \sys{} achieves the lowest p95 call latency on both Airline and Retail, cutting Retail p95 latency by $22.3\text{--}35.0\%$ relative to external baselines.

We make three contributions:
\begin{enumerate}[leftmargin=1.2em,itemsep=0.2pt,topsep=0.8pt]
\item \textbf{From cache residency to recovery obligations.} We show how discounting waiting sessions and overlooking recurrent checkpoint costs compound memory pressure. \sys{} uses the same obligation chain to budget for returning sessions and identify the resident pages to protect.
\item \textbf{Cost-aware fork capture and trimming.} We derive when moving a checkpoint earlier reduces expected recomputation and develop a causal quantile predictor for edit boundaries. By preserving a recovery point before the next edit, fork capture lets \sys{} shorten the retained prefix and admit more sessions.
\item \textbf{State retention as concurrency control.} We show that the same serving policy can improve performance by adjusting concurrency in opposite directions. On OpenHands, \sys{} curbs excess concurrency and cuts makespan by $26.9\%$. On SWE-agent, selective trimming increases uncached prefill by $3.6\%$ but raises mean live concurrency by $40.1\%$ and cuts makespan by $15.2\%$.
\end{enumerate}

\section{The Cost of Prefix Reuse in Hybrid LLMs}
\label{sec:motivation}

\subsection{Decomposing Prefix Recovery Loss}
\label{sec:pool}

How many tokens must a hybrid model recompute even when their KV pages remain in cache? We answer this question by comparing three prefix lengths at admission.

\paragraph{From prefix overlap to exact reuse.}
For turn $t$ of session $s$, let $d_{s,t}$ be the length of the longest prefix that prompt $x_{s,t}$ shares with any earlier prompt, including prompts from other sessions. We measure overlap at the cache's matching granularity (\S\ref{sec:setup}). Within this overlap, let $f_{s,t}$ be the length of the longest prefix for which all full-attention (FA) KV pages are resident.

An attention-only model can reuse all $f_{s,t}$ tokens; a hybrid model additionally requires a complete recurrent checkpoint at $p \le f_{s,t}$. Let $\mathcal{C}$ denote resident pages and $\mathcal{R}_{s,t}(p)$ the checkpoint pages matching the first $p$ tokens of $x_{s,t}$ (from any session), with $\mathcal{R}_{s,t}(0) = \varnothing$. The longest reusable prefix is
\begin{equation}
\label{eq:hit}
h_{s,t} = \max\bigl\{0 \le p \le f_{s,t} \mid \mathcal{R}_{s,t}(p) \subseteq \mathcal{C}\bigr\},
\end{equation}
recomputing $f_{s,t} - h_{s,t}$ tokens whose KV pages are resident.

\paragraph{Two sources of recovery loss.}
We sum each length over the same set of turns and normalize by the total number of prompt tokens,
\[
(H_{\mathrm{pot}}, H_{\mathrm{KV}}, H_{\mathrm{hyb}})
=
\frac{\sum_{s,t}(d_{s,t}, f_{s,t}, h_{s,t})}{\sum_{s,t}|x_{s,t}|}.
\]
These fractions measure potential reuse, resident KV coverage, and realized hybrid reuse, respectively. Since $h_{s,t} \le f_{s,t} \le d_{s,t}$, total prefix recovery loss decomposes into two nonnegative terms,
\begin{equation}
\label{eq:orthgap}
H_{\mathrm{pot}} - H_{\mathrm{hyb}}
=
\underbrace{(H_{\mathrm{pot}} - H_{\mathrm{KV}})}_{G_{\mathrm{KV}}}
+
\underbrace{(H_{\mathrm{KV}} - H_{\mathrm{hyb}})}_{G_{\mathrm{ckpt}}}.
\end{equation}
The \emph{KV residency gap} $G_{\mathrm{KV}}$ measures the loss due to incomplete KV coverage. The \emph{coupled recovery loss} $G_{\mathrm{ckpt}}$ measures the additional loss incurred when a matching recurrent checkpoint is unavailable despite the presence of the corresponding KV pages. This checkpoint may never have been saved or may have been evicted. For attention-only models, $H_{\mathrm{hyb}} = H_{\mathrm{KV}}$ and $G_{\mathrm{ckpt}} = 0$.

Similar total losses can mask different bottlenecks. In two Qwen3.5-4B workloads with tool waits, realized reuse falls about $44$ percentage points short of potential reuse. On OpenHands with ThunderAgent, incomplete KV coverage accounts for nearly all of this loss (Table~\ref{tab:main}). On SWE-agent with tail-only checkpointing, missing checkpoints account for $23.6$ points, over half the loss (Table~\ref{tab:ablation}, Seed~96).

\subsection{Checkpoint Retention and Session Concurrency}
\label{sec:model}

How much memory should a session reserve for future reuse? An additional checkpoint can save recomputation on the next turn, but it leaves less memory for other sessions.

\paragraph{A shared memory budget.}
Full-attention and recurrent layers share a pool of $\Bpool$ equal-sized pages \citep{kwon2023vllm}. Each KV page stores the states of $B$ tokens. A checkpoint across all recurrent layers occupies $g$ pages, the same space as the KV states of $gB$ tokens (Table~\ref{tab:backends}).

Consider one prefix chain per session, with no shared pages across sessions. Let $\mathcal{K}_s$ denote the set of checkpoint offsets selected for retention by session $s$. All checkpoints along the same prefix chain share the underlying KV pages. The KV footprint therefore depends on the retained prefix length $\ell_s = \max(\{0\} \cup \mathcal{K}_s)$, while the recurrent state footprint depends on the number of checkpoints $K_s = |\mathcal{K}_s|$. We define the session's \emph{recovery obligation}, measured in pages, as
\[
w_s =
\underbrace{\left\lceil\frac{\ell_s}{B}\right\rceil}_{\text{KV pages}}
\;+\;
\underbrace{\vphantom{\left\lceil\frac{\ell_s}{B}\right\rceil} gK_s}_{\text{Checkpoint pages}}.
\]
Eviction alone leaves this obligation unchanged. For fixed $\ell_s$ and $K_s$, checkpoint placement can substantially affect prefix reuse without changing memory demand. Trimming, in contrast, reduces the obligation by shortening the retained prefix and removing checkpoints. Under a shared memory budget, we jointly optimize session admission and checkpoint retention:
\begin{equation}
\label{eq:unified_obj}
\begin{aligned}
\max_{\mathcal{L},\; \{\mathcal{K}_s\}} \quad &\mathrm{Goodput}\bigl(\mathcal{L}, \{\mathcal{K}_s\}\bigr) \\
\text{s.t.} \quad &\sum_{s \in \mathcal{L}} w_s \le \Bpool.
\end{aligned}
\end{equation}
Equation~\eqref{eq:unified_obj} describes the budget for retaining all selected state. In practice, the system must choose what to retain before it knows when a session will return or how its prompt will change.

\paragraph{Placement and eviction.}
Equation~\eqref{eq:orthgap} identifies which state is missing at admission; to guide retention and protection, we next separate losses due to checkpoint placement from those due to eviction. Let $d$ denote the overlap between two consecutive prompts in one session, restricting reuse to the earlier prompt's chain. If all selected state survives, the model can reuse $a = a_{\mathcal{K}}(d) = \max(\{0\} \cup \{p \in \mathcal{K} : p \le d\})$ tokens. Let $h$ denote the length actually reused from these selected states. Since $h \le a \le d$, the expected number of shared tokens recomputed per turn is
\begin{equation}
\label{eq:rcost}
\mathbb{E}[d - h]
=
\underbrace{\mathbb{E}[d - a]}_{\mathcal{R}_{\mathrm{place}}}
+
\underbrace{\mathbb{E}[a - h]}_{\mathcal{R}_{\mathrm{ev}}}.
\end{equation}
Here $\mathcal{R}_{\mathrm{place}}$ measures the cost of the selected offsets, including any deliberate trimming. Evicting a checkpoint while its KV pages remain can contribute to $G_{\mathrm{ckpt}}$ in~\eqref{eq:orthgap} and to $\mathcal{R}_{\mathrm{ev}}$ in~\eqref{eq:rcost}.

\begin{proposition}[Memory Pressure and Recovery Cost]
\label{prop:model}
Consider independent sessions, each retaining $M$ full KV pages and $K \ge 1$ recurrent checkpoints, including a tail checkpoint at $c = MB$.
(i) \textbf{Eviction.} Suppose $d \ge c$ and the chain is fully resident. Losing either the final KV page or any page of the tail checkpoint invalidates reuse at $c$. The model must recompute at least the distance $\Delta p$ to the preceding checkpoint, or to the start if none remains. With a single checkpoint ($K{=}1$), this requires recomputing all $MB$ tokens, $M$ times the cost of evicting the final KV page in an attention-only model.
(ii) \textbf{Admission.} Each session requires $w = M + gK$ pages, allowing at most $\lfloor \Bpool / w \rfloor$ complete chains to coexist. Suppose a controller estimates the footprint of an active session as $\widehat{w} > 0$ pages and discounts waiting sessions by assigning them a relative weight $\bar{\delta} \in [0, 1]$. Let $\alpha$ denote the fraction of waiting sessions, with $\alpha(1 - \bar{\delta}) < 1$. Under a continuous approximation, filling the admission budget $\theta \Bpool$ ($0 < \theta \le 1$) yields a demand-to-capacity ratio of
\begin{equation}
\label{eq:acrit}
\rho \;=\; \frac{\theta}{1 - \alpha(1 - \bar{\delta})} \cdot \frac{M + gK}{\widehat{w}}.
\end{equation}
The selected states exceed the available memory whenever $\rho > 1$.
(iii) \textbf{Trimming.} Suppose the policy selects only an interior checkpoint $p$ and the tail $c$, with $0 < p < c$. Trimming to $p$ reduces the obligation by $M - \lceil p/B \rceil + g$ pages. The increase in placement loss on the next turn is
\[
a_{\{p,c\}}(d) - a_{\{p\}}(d) = (c - p)\mathbf{1}\{d \ge c\}.
\]
Taking conditional expectations gives $\Delta\mathcal{R}_{\mathrm{trim}} = (c - p)\Pr(d \ge c \mid p, c)$.
\end{proposition}

Equation~\eqref{eq:acrit} reveals two sources of oversubscription. Discounting waiting sessions increases memory pressure even when footprint estimates are accurate. At $\theta{=}0.85$, a controller that ignores waiting sessions exceeds capacity once their fraction surpasses $15\%$. A token-based controller that additionally overlooks recurrent states ($\widehat{w}{=}M$) amplifies this pressure by a further factor of $1 + gK/M$. Together with the recomputation amplification in part~(i), these effects explain why hybrid serving can be particularly sensitive to over-admission. Adding evenly spaced checkpoints shortens the fallback distance but leaves room for fewer chains. Appendix~\ref{app:proofs} proves the proposition, bounds expected placement loss, and extends the analysis to time-decayed accounting (\S\ref{sec:corroboration}).

Keeping the tail costs memory throughout the wait and saves work only if the next prompt matches through $c$, whereas an interior checkpoint before an edit preserves shared-prefix reuse (\S\ref{sec:lifecycle}).

\section{\sys{}: Obligation-Driven Serving}
\label{sec:method}

\sys{} represents each session's recovery obligation as a \emph{dynamic obligation chain} $C_s$ of KV pages and complete recurrent checkpoints selected at turn completion (Figure~\ref{fig:overview}c). Its size determines the session's admission charge across tool waits (\S\ref{sec:wdoor}), its resident pages guide protection during scheduling (\S\ref{sec:dexec}), and selective trimming shortens $C_s$ after recurring context edits (\S\ref{sec:lifecycle}).

\subsection{Persistent Admission Ledger}
\label{sec:wdoor}

Occupancy-based controllers treat pages evicted during tool waits as free admission capacity, triggering a feedback loop of over-admission and cascading evictions. To address both sources of underestimation in~\eqref{eq:acrit}, \sys{} charges for both KV and checkpoint pages and gives waiting chains full weight until they return or expire within horizon $\tau$ (the empirical $80\text{th}$ percentile of recent inter-turn gaps, clipped to $[2, 60]\,\mathrm{s}$; Appendix~\ref{app:pasm}).

Let $\mathcal{L}$ denote the set of tracked sessions that are running, queued, or waiting within $\tau$. Each session $s \in \mathcal{L}$ contributes a budgeted obligation
\[
\widehat{w}_s =
\begin{cases}
|C_s| & \text{if } s \text{ is waiting within } \tau, \\
\lceil L_s / B \rceil + 2g & \text{if } s \text{ is running or queued,}
\end{cases}
\]
where $L_s$ is the current token count of session $s$ and $2g$ budgets for up to two checkpoints. While $s$ waits within $\tau$, $|C_s|$ remains fixed even if some of its pages are evicted. Summing over tracked sessions defines the persistent ledger
\begin{equation}
\label{eq:wdoor}
\Wdoor = \sum_{s \in \mathcal{L}} \widehat{w}_s + n_{\mathrm{tip}},
\end{equation}
where $n_{\mathrm{tip}}$ counts additional resident pages protected on earlier prompt branches (Appendix~\ref{app:pasm}). A new session $r$ enters $\mathcal{L}$ only upon admission; to leave headroom for suffix growth, we charge its full prompt, including shared tokens, at $w_{\mathrm{new}}(r) = \lceil L_r / B \rceil + 2g$. Normal admission requires $\Wdoor + w_{\mathrm{new}}(r) \le \theta_d \Bpool$ together with the step-level checks below. The allocator can therefore reclaim a waiting session's physical pages for active requests without reducing that session's budgeted obligation $\widehat{w}_s$ (Appendix~\ref{app:proofs}).

\subsection{Asymmetric Page Protection}
\label{sec:dexec}

Accounting for future demand prevents over-admission, yet a returning turn can still displace another waiting session's cached state. Classify a returning turn as \emph{warm} if its intact cached prefix at arrival covers at least half of its prompt, and \emph{cold} otherwise. Protecting every waiting chain equally carries an opportunity cost, because it can delay a returning turn that requires only a few additional pages. On OpenHands with tool waits, covering the uncached suffix and one checkpoint takes a median of $5$ pages for warm turns and $32$ for cold turns (Table~\ref{tab:escapes}). We therefore allow warm turns to reclaim softly protected pages within the execution budget, while requiring cold turns and new sessions to preserve them.

At each step, $\Dexec$ counts running and pinned pages, protected queued arrival hits and branch tips, newly released chains (up to $2\,\mathrm{s}$), and pending prefill. On Gated DeltaNet (GDN), $\nsoft$ counts additional resident pages of chains waiting in $(2\,\mathrm{s}, \tau]$; these pages remain eligible for eviction behind unprotected free pages.

Starting from $D = \Dexec$, Algorithm~\ref{alg:obligo} accumulates each admitted request's incremental demand $\Delta(r)$ (its uncached KV pages not yet in $\Dexec$ plus one $g$-page checkpoint), explicitly budgeting known recovery obligations while reserving headroom for uncertain tool outputs and token generation. New sessions must satisfy both the persistent ledger budget ($\theta_d{=}0.85$ on $\Wdoor$) and a stricter execution and mean-growth limit ($\theta_a{=}0.75$ on $D$, including projected commitment $(n{+}1)\hat{m}$). Returning turns may use a larger execution budget ($\theta_p{=}0.93$ on $D$), leaving headroom for subsequent decoding. For a warm turn, we check only $D + \Delta(r) \le \theta_p \Bpool$. Cold turns and new sessions must also satisfy
\begin{equation}
\label{eq:shield}
D + \nsoft + \Delta(r) \le \Bpool.
\end{equation}
Holding the initial soft-protected count $S_0 = \nsoft$ fixed throughout a scheduling pass guarantees that once admitted warm turns displace a protected page, no subsequent cold turn or new session can pass~\eqref{eq:shield} in that pass (Proposition~\ref{prop:shield}, with liveness bypasses in Appendix~\ref{app:pasm}).

\begin{algorithm}[t]
\caption{Normal-Step Admission Pass}
\label{alg:obligo}
\begin{algorithmic}[1]
\footnotesize
\INPUT Requests ordered by session start within each class, $(\theta_a, \theta_d, \theta_p) = (0.75, 0.85, 0.93)$
\STATE $D \gets \Dexec$, $\;S_0 \gets \nsoft$, $\;W \gets \Wdoor$, $\;n \gets |\mathcal{L}|$
\STATE $A \gets \varnothing$, $\;\mathrm{held} \gets \textbf{false}$
\FOR{class $Q$ in $(Q_{\mathrm{warm}}, Q_{\mathrm{cold}})$}
  \FOR{each $r$ in $Q$}
    \IF{$D + \Delta(r) > \theta_p \Bpool$ \textbf{or} ($r$ is cold \textbf{and} $D + S_0 + \Delta(r) > \Bpool$)}
      \STATE $\mathrm{held} \gets \textbf{true}$; \;\textbf{break} this class
    \ENDIF
    \STATE $A \gets A \cup \{r\}$, $\;D \gets D + \Delta(r)$
  \ENDFOR
\ENDFOR
\STATE \textbf{if} $\mathrm{held}$ \textbf{then return} $A$
\FOR{each new session $r$ in $Q_{\mathrm{door}}$}
  \STATE $\hat{m} \gets D / n$ if $n > 0$, else $0$
  \STATE \textbf{if} $W + w_{\mathrm{new}}(r) > \theta_d \Bpool$ \textbf{or} $D + S_0 + \Delta(r) > \Bpool$ \textbf{then break}
  \STATE \textbf{if} $\max\{D + \Delta(r),\, (n + 1)\hat{m}\} > \theta_a \Bpool$ \textbf{then break}
  \STATE $A \gets A \cup \{r\}$, $\;D \gets D + \Delta(r)$, $\;W \gets W + w_{\mathrm{new}}(r)$, $\;n \gets n + 1$
\ENDFOR
\STATE \textbf{return} eligible requests $A$ to the engine scheduler
\end{algorithmic}
\end{algorithm}

\subsection{Checkpoint Placement and Trimming}
\label{sec:lifecycle}

An edit before the turn-$t$ tail $c_t$ prevents reuse of that checkpoint (Figure~\ref{fig:overview}b). \sys{} decides where to save an interior checkpoint during prefill and whether to retain the tail at turn completion.

\paragraph{Asymmetric placement loss.}
Consider consecutive prompts in one session with overlap $d < c_t$. With one interior checkpoint $p$ and no eviction, the placement loss from~\eqref{eq:rcost} is discontinuous:
\begin{equation}
\label{eq:discont_loss}
d - a_{\{p, c_t\}}(d) =
\begin{cases}
d - p & \text{if } p \le d, \\
d & \text{if } p > d.
\end{cases}
\end{equation}
Moving to an earlier offset $0 < p' < p$ gains $p'$ tokens if $p' \le d < p$, loses $p - p'$ tokens if $d \ge p$, and has no effect if $d < p'$. For fixed candidates, moving earlier lowers expected placement loss exactly when
\begin{equation}
\label{eq:marginal_shift}
p' \Pr(p' \le d < p) \;>\; (p - p') \Pr(d \ge p),
\end{equation}
where probabilities condition on the observed history and $d < c_t$ (Appendix~\ref{app:proofs}). A long prefix $p'$ can justify moving a short distance $p - p'$ earlier even when edits between the two candidates have modest probability.

\paragraph{Predicting the next edit.}
We number messages backward from the last message at rank zero. For each edit, \sys{} records the rank of the first affected message in the previous prompt and predicts the next edit rank using the empirical $q$-quantile of the last eight observed edit ranks, $\hat{k} = \lceil Q_q(\mathrm{editRanks}) \rceil$ ($q \in [0.5, 1]$; Algorithm~\ref{alg:pred}). When observed edit ranks are constant, all quantiles select the same checkpoint location. Under variable edit windows,~\eqref{eq:marginal_shift} favors larger $q$, selecting earlier checkpoints to reduce the risk of overshooting the next fork.

\begin{algorithm}[t]
\caption{Causal Quantile Placement and Selective Trimming}
\label{alg:pred}
\begin{algorithmic}[1]
\footnotesize
\INPUT Prompt $x_t$, message starts $\mathcal{M}_t$, grid unit $U$, quantile $q \in [0.5, 1]$
\STATE Maintain last eight edit ranks $\mathrm{editRanks}$, eight transition flags $\mathrm{editHist}$, and check $\mathrm{lastValid}$ (initially \textbf{false})
\IF{a previous prompt $x_{t-1}$ exists}
  \STATE $d_{\mathrm{prev}} \gets \mathrm{LCP}(x_{t-1}, x_t)$, $\;\mathrm{isEdit} \gets (d_{\mathrm{prev}} < |x_{t-1}| - 8)$
  \STATE Append $\mathrm{isEdit}$ to $\mathrm{editHist}$
  \STATE \textbf{if} $\mathrm{isEdit}$ \textbf{then} append $|\{m \in \mathcal{M}_{t-1} : m > d_{\mathrm{prev}}\}|$ to $\mathrm{editRanks}$
  \STATE \textbf{if} $p_{\mathrm{prev}} > 0$ \textbf{then} $\mathrm{lastValid} \gets (\mathrm{isEdit} \land p_{\mathrm{prev}} \le d_{\mathrm{prev}})$
\ENDIF
\STATE $\pdiv \gets 0$
\IF{$\mathrm{editRanks} \neq \varnothing$ \textbf{and} $|\mathcal{M}_t| > 0$}
  \STATE $\hat{k} \gets \lceil Q_q(\mathrm{editRanks}) \rceil$, $\;j \gets |\mathcal{M}_t| - 1 - \hat{k}$
  \STATE \textbf{if} $j \ge 0$ \textbf{then} set $\pdiv \gets U \lfloor (\mathcal{M}_t[j] + 1) / U \rfloor$ if strictly inside $(0, c_t)$
\ENDIF
\STATE Store $(x_t, \mathcal{M}_t)$ and $p_{\mathrm{prev}} \gets \pdiv$ for the next turn
\STATE \textbf{During prefill:} export checkpoints at $c_t$ and at $\pdiv$ (if $\pdiv > 0$)
\IF{turn completes with $\pdiv > 0$, $\mathrm{lastValid}$, and $>50\%$ edits in $\mathrm{editHist}$}
  \STATE $P \gets \{p \in \mathrm{complete}(C_s) : p \le \pdiv\}$
  \STATE \textbf{if} $P \neq \varnothing$ \textbf{then} shorten $C_s$ through $p^\star = \max P$
\ENDIF
\end{algorithmic}
\end{algorithm}

\paragraph{Selective suffix trimming.}
\sys{} trims a chain only when edits exceed half of recent transitions and the last evaluated prediction fell on the safe side, leaving chains intact on append-only or irregular traces (Proposition~\ref{prop:model}(iii)). Trimming shortens $C_s$ to the deepest complete checkpoint $p^\star \le \pdiv$ without invalidating the excluded pages' cached hashes: the ledger immediately drops $|C_s| - |C_s^{\mathrm{trim}}|$ pages and releases protection on the suffix, leaving those pages available for opportunistic reuse until reclaimed. If the next prompt matches through $p^\star$ and its prefix and checkpoint remain resident, reuse reaches at least $p^\star$, adding at most $\min(d, c_t) - p^\star$ prefill tokens over the untrimmed chain (Proposition~\ref{prop:trim}, Appendix~\ref{app:proofs}).

\subsection{Backend Support and Overhead}
\label{sec:backends}

\sys{} applies the same admission rules across Gated DeltaNet (GDN) and Mamba-2 (Table~\ref{tab:backends}). On GDN (Qwen3.5), a fused Triton kernel exports interior and tail checkpoints without splitting prefill chunks, supporting selective post-fork trimming and soft waiting protection ($\nsoft$); our Mamba-2 backend (Nemotron-H 9B, $143\,\mathrm{MB}$ per checkpoint) retains chunk-end checkpoints with releasable pins, and both backends suppress optional states under memory pressure (Appendix~\ref{app:pasm}). Checkpoint reuse matches uncached top-1 predictions at $99.5\text{--}99.6\%$ of teacher-forced positions (Appendix~\ref{app:fidelity}), and ledger passes average $0.21\text{--}0.40\,\mathrm{ms}$ ($<0.8\%$ of wall time).

\begin{table}[t]
\caption{Checkpoint export and waiting-state protection across hybrid backends sharing \sys{}'s admission layer.}
\label{tab:backends}
\centering
\footnotesize
\setlength{\tabcolsep}{3.5pt}
\begin{tabular}{@{}lcc@{}}
\toprule
 & \textbf{Qwen3.5} & \textbf{Nemotron-H} \\
 & 4B / 9B / 27B (GDN) & 9B (Mamba-2) \\
\midrule
Tokens per KV page $B$ & $528\text{--}784$ & $1{,}312$ \\
Pages per checkpoint $g$ & $3\text{--}4$ & $7$ ($143\,\mathrm{MB}$) \\
Page pool $\Bpool$ & $1{,}277\text{--}1{,}837$ & $1{,}460$ \\
Checkpoint locations & Interior and tail & Chunk end only \\
Suffix trimming & Selective (post-fork) & Not supported \\
Protection during waits & Soft ($\nsoft$) after $2\,\mathrm{s}$ & Releasable pins \\
\bottomrule
\end{tabular}
\vspace{-0.08in}
\end{table}

\begin{table*}[t]
\caption{\textbf{With tool waits, \sys{} outperforms every external baseline on all three workloads, reducing makespan by up to 18.2\% over each workload's fastest external baseline (and up to 37.8\% overall).}
Mix uses Nemotron-H 9B and the other workloads use Qwen3.5-4B.
Time is batch makespan in seconds; bold marks the shortest time per workload.
Hit rates are percentages, with $(G_{\mathrm{KV}}, G_{\mathrm{ckpt}})$ in percentage points relative to potential reuse $H_{\mathrm{pot}}$ (\S\ref{sec:pool}).}
\label{tab:main}
\centering
\fontsize{8}{9.5}\selectfont
\setlength{\tabcolsep}{2.0pt}
\renewcommand{\arraystretch}{1.04}
\begin{tabular*}{\textwidth}{@{\extracolsep{\fill}}lrcrcrcrc@{}}
\toprule
& \multicolumn{6}{c}{With tool waits} & \multicolumn{2}{c}{Without tool waits} \\
\cmidrule(lr){2-7}\cmidrule(l){8-9}
& \multicolumn{2}{c}{OpenHands} & \multicolumn{2}{c}{SWE-agent} & \multicolumn{2}{c}{Mix} & \multicolumn{2}{c}{OpenHands} \\
& \multicolumn{2}{c}{$H_{\mathrm{pot}}=95.6\%$} & \multicolumn{2}{c}{$H_{\mathrm{pot}}=64.7\%$} & \multicolumn{2}{c}{$H_{\mathrm{pot}}=81.9\%$} & \multicolumn{2}{c}{$H_{\mathrm{pot}}=95.6\%$} \\
\cmidrule(lr){2-3}\cmidrule(lr){4-5}\cmidrule(lr){6-7}\cmidrule(l){8-9}
System & Time $\downarrow$ & $H_{\mathrm{hyb}}$ (gaps) & Time $\downarrow$ & $H_{\mathrm{hyb}}$ (gaps) & Time $\downarrow$ & $H_{\mathrm{hyb}}$ (gaps) & Time $\downarrow$ & $H_{\mathrm{hyb}}$ (gaps) \\
\midrule
\multicolumn{9}{@{}l}{\emph{External baselines}} \\
TTL pinning ($C=36$) & 4,165 & 54.9 (40.7, 0.0) & 4,140 & 47.2 (17.3, 0.2) & 6,484 & 50.3 (29.1, 2.5) & 1,540 & 83.3 (12.0, 0.3) \\
ThunderAgent & 3,648 & 52.1 (43.5, 0.0) & 4,649 & 34.0 (30.6, 0.1) & 7,722 & 33.8 (46.4, 1.6) & 996 & 93.2 (2.2, 0.2) \\
Gateway Budgeter & 4,614 & 92.4 (3.2, 0.1) & 5,111 & 55.9 (8.6, 0.2) & 5,473 & 63.7 (15.9, 2.3) & 1,120 & 93.8 (1.7, 0.1) \\
FlashStates ($C=36$) & 4,698 & 49.3 (46.2, 0.0) & 4,598 & 40.2 (24.3, 0.2) & 7,162 & 39.5 (39.3, 3.1) & 2,224 & 70.8 (24.7, 0.1) \\
FlashStates + Gateway Budgeter & 4,794 & 69.4 (25.6, 0.6) & 5,537 & 22.7 (29.4, 12.6) & 6,753 & 44.5 (33.7, 3.7) & 1,152 & 93.2 (2.4, 0.0) \\
FlashStates + CONCUR & 4,718 & 49.4 (46.2, 0.0) & 5,126 & 35.6 (28.8, 0.2) & 6,282 & 54.9 (23.9, 3.0) & 991 & 95.5 (0.1, 0.0) \\
\midrule
\multicolumn{9}{@{}l}{\emph{\sys{} and component controls}} \\
FlashStates + \sys{} admission & 3,601 & 77.0 (15.8, 2.8) & 4,649 & 48.5 (14.0, 2.1) & 5,245 & 66.9 (10.6, 4.4) & 1,217 & 94.9 (0.6, 0.1) \\
\sys{} (tuned static window) & 3,015 & 83.6 (11.8, 0.2) & 3,941 & 53.0 (11.2, 0.4) & \textbf{5,143} & 68.4 (9.0, 4.5) & \textbf{942} & 95.2 (0.3, 0.1) \\
\textbf{\sys{}} & \textbf{2,983} & 84.9 (10.6, 0.2) & \textbf{3,783} & 54.2 (10.1, 0.4) & 5,284 & 62.1 (11.8, 7.9) & 1,004 & 95.6 (0.0, 0.0) \\
\bottomrule
\end{tabular*}
\par\smallskip
\parbox{\textwidth}{\footnotesize $C$ limits in-flight sessions (including sessions waiting on tools). With tool waits, both $C=36$ baselines adapt the pin duration to the 80th percentile of recent return intervals. The tuned 36-session window adds a working-set check.}
\vspace{-0.10in}
\end{table*}

\section{Experiments}
\label{sec:eval}

\subsection{Experimental Setup}
\label{sec:setup}

\paragraph{Models and hardware.}
We evaluate Qwen3.5-4B, 9B, and 27B and Nemotron-H 9B on NVIDIA A800-80GB GPUs using vLLM~0.31 ($16$-token hash grid, FP32 recurrent states). Qwen3.5-27B runs with two-way tensor parallelism, and the other models use one GPU per replica (Table~\ref{tab:backends}; memory settings in Appendix~\ref{app:backends}).

\paragraph{Workloads.}
We replay five trace families with tool-wait durations from CacheWise \citep{tiwari2026cachewise}: append-only OpenHands, SWE-agent ($87.6\%$ fixed-window context edits), OpenHands Token-Budget Mask (variable-rank edits under a $3\mathrm{K}$-token budget), a $1{:}1$ OpenHands/SWE-agent Mix, and SWE-Summary, plus an uninterrupted single-server 3-phase shift (SWE-agent $\to$ OpenHands $\to$ SWE-agent). For live autoregressive execution, we run $\tau^2$-Bench \citep{barres2025tau2} on Qwen3.5-9B across Airline, Retail, and rolling-masked Retail.

\paragraph{Baselines and controls.}
Main comparisons share the same vLLM engine, checkpoint export, and queued-hit protection (Appendix~\ref{app:backends}). We compare against \textbf{TTL pinning} ($C{=}36$, plus uncapped on live tasks and Appendix~\ref{app:offload}), \textbf{ThunderAgent} \citep{kang2026thunderagent}, \textbf{Gateway Budgeter} \citep{huang2026bursts}, \textbf{CONCUR} \citep{chen2026concur}, and \textbf{FlashStates} \citep{li2026flashstates} (paired with $C{=}36$, Gateway Budgeter, CONCUR, and Refault-AIMD). Two controls isolate each layer: pairing FlashStates with \textbf{\sys{} admission}, and running the \sys{} backend under fixed limits $C$ ($4\text{--}72$) and a \textbf{tuned static window} ($36$ sessions plus a working-set check, within $3.8\%$ of per-setting static optima on development sweeps).

\paragraph{Reporting protocol and metrics.}
\sys{}'s thresholds (Algorithm~\ref{alg:obligo}; Table~\ref{tab:params}) were set once on Qwen3.5-4B (Seed~75) and held fixed across all models and workloads. Unless noted otherwise, trace-replay results average three held-out seeds (Seeds~96--98; Appendices~\ref{app:closed} and~\ref{app:openloop}), measuring prefix reuse once per turn at first admission alongside batch \emph{makespan}, \emph{uncached prefill}, tracked \emph{live} sessions, and $(G_{\mathrm{KV}}, G_{\mathrm{ckpt}})$ in~\eqref{eq:orthgap}. Online Poisson runs at rate $r$ count a session as meeting the standard \emph{Session-SLO} if it finishes with first-turn TTFT $T_1 \le 120\,\mathrm{s}$ (including admission queueing) and $\ge 95\%$ of follow-ups $\le 10\,\mathrm{s}$ ($60\,\mathrm{s}$ and $5\,\mathrm{s}$ under the strict SLO); \emph{peak goodput} averages per-seed maxima $\max_r r \cdot \mathrm{Att}(r)$.

\subsection{Closed-Loop Performance}
\label{sec:closed}
\label{sec:corroboration}

\paragraph{Performance under tool waits.}
\sys{} outperforms every external baseline across all three tool-wait workloads in Table~\ref{tab:main}, reducing makespan by $3.5\text{--}18.2\%$ below each workload's fastest external system and up to $37.8\%$ overall. Competing controllers fail at opposite extremes: on OpenHands, Gateway Budgeter restricts concurrency to preserve $92.4\%$ reuse ($G_{\mathrm{KV}}{=}3.2\text{ pp}$) yet takes $54.7\%$ longer than \sys{}, whereas ThunderAgent discounts waiting sessions and loses $G_{\mathrm{KV}}{=}30.6\text{--}46.4\text{ pp}$ ($+22.3\text{--}46.1\%$ slower). Reactive controllers paired with FlashStates (CONCUR and six Refault-AIMD settings) likewise over-admit or oscillate under tool waits ($+18.9\%$ to $4.9\times$ slower; Appendix~\ref{app:closed}).

\begin{figure*}[t]
\centering
\includegraphics[width=\textwidth]{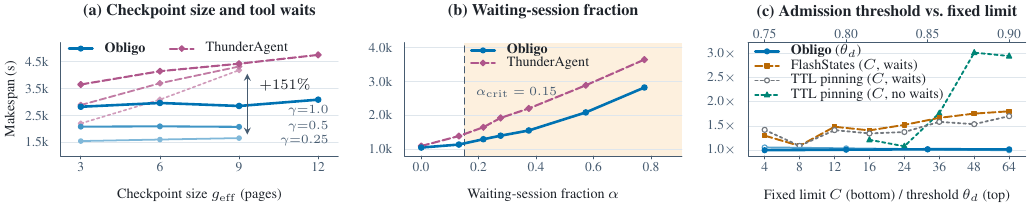}
\vspace{-0.16in}
\caption{\textbf{\sys{} remains stable across checkpoint sizes, tool-wait durations, and admission thresholds.} Controlled sweeps on Qwen3.5-4B (Seed~96; no-wait curve in (c) uses development Seed~75): \textbf{(a)} 2D $(g_{\mathrm{eff}}, \gamma)$ sweep ($g_{\mathrm{eff}} \in \{3,6,9,12\}$, $\gamma \in \{0.25, 0.5, 1.0\}$), where ThunderAgent takes up to $151\%$ longer than \sys{}; \textbf{(b)} wait-duration sweep across waiting-session fraction $\alpha$ ($\gamma \in [0,1]$, $g_{\mathrm{eff}}{=}3$), where $\rho_{\mathrm{TA}}(g_{\mathrm{eff}},\gamma)$ tracks refaults and makespan without fitting ($r_s{=}0.92$); \textbf{(c)} normalized makespan across admission threshold $\theta_d \in [0.75, 0.90]$ (top) versus fixed session limit $C$ ($4\text{--}64$, bottom).}
\label{fig:phase}
\vspace{-0.10in}
\end{figure*}

\paragraph{Admission and cache attribution.}
Without retuning, \sys{} beats the tuned static window on OpenHands with waits ($-1.1\%$) and SWE-agent ($-4.0\%$) while staying within $2.7\text{--}6.6\%$ on Mix and no-wait OpenHands (and exceeding it in online 27B goodput; Table~\ref{tab:app_open}). Makespan remains flat across $\theta_d \in [0.75, 0.90]$, whereas the best fixed limit shifts from $C{=}8$ with waits to $C{=}24$ without waits and still trails \sys{} by $2.6\text{--}6.9\%$ (Figure~\ref{fig:phase}c). On FlashStates, switching from $C{=}36$ to \sys{} admission cuts makespan by $23.4\%$ on OpenHands with waits and $26.8\%$ on Mix ($8.0\%$ on SWE-agent with trimming; Table~\ref{tab:crossed_sb}); holding \sys{} admission fixed, \sys{}'s GDN backend reduces makespan by a further $10.5\text{--}17.5\%$ (with trimming on both SWE-agent backends; Tables~\ref{tab:ablation} and~\ref{tab:app_closed}). Without host DRAM, the GPU-only tuned window also beats $48\,\mathrm{GiB}$ host KV offloading by $5.4\text{--}14.6\%$ and runs $4.1\text{--}4.4\times$ faster than Marconi eviction and SGLang (Appendix~\ref{app:offload}).

\paragraph{Checkpoint size and wait duration.}
Scaling tool waits by $\gamma \in [0, 1]$ and effective checkpoint size $g_{\mathrm{eff}} \in \{3, 6, 9, 12\}$ on Qwen3.5-4B directly tests Proposition~\ref{prop:model} (Figure~\ref{fig:phase}a--b). At $\gamma{=}0.25$, tripling checkpoint size from $3$ to $9$ pages raises ThunderAgent's makespan by $89.5\%$ versus $7.1\%$ for \sys{} ($151.3\%$ slower at $g_{\mathrm{eff}}{=}9$), and Eq.~\eqref{eq:acrit}'s pressure $\rho_{\mathrm{TA}}(g_{\mathrm{eff}},\gamma)$ tracks both refault rate and makespan across all 14 settings without fitting ($r_s{=}0.92$; Appendix~\ref{app:proofs}). Under identical tool waits, ThunderAgent sustains a $95.1\%$ hit rate on attention-only Qwen3-4B ($g{=}0$) versus $52.1\%$ on hybrid Qwen3.5-4B ($g{=}3$; Appendix~\ref{app:sweeps}).

\subsection{Admission and Page Protection}
\label{sec:ablation}

\begin{table}[t]
\caption{\textbf{\sys{} adjusts concurrency in opposite directions across tool-wait and context-edit regimes.} Qwen3.5-4B with tool waits. Live is mean tracked sessions; Teardowns count discarded waiting chains; Prefill is uncached prompt tokens in millions; gaps are in percentage points.}
\label{tab:ablation}
\centering
\scriptsize
\setlength{\tabcolsep}{1.4pt}
\renewcommand{\arraystretch}{1.04}
\begin{tabular*}{\columnwidth}{@{\extracolsep{\fill}}lrrrrrr@{}}
\toprule
Variant & Live & Teardowns & Prefill & $G_{\mathrm{KV}}$ & $G_{\mathrm{ckpt}}$ & Time (s) \\
\midrule
\multicolumn{7}{@{}l}{\emph{A. OpenHands, cumulative admission and protection}} \\
Execution budget only & 106.7 & 1,604 & 48.9 & 37.1 & 0.4 & 4,079 \\
$+$ Persistent ledger & 53.6 & 592 & 29.7 & 20.8 & 0.3 & 3,498 \\
$+$ Warm-first priority & 50.4 & 0 & 27.2 & 18.7 & 0.2 & 3,381 \\
$+$ Asymmetric shield (\textbf{\sys{}}) & 41.0 & 0 & 17.6 & 10.6 & 0.2 & \textbf{2,983} \\
\midrule
\multicolumn{7}{@{}l}{\emph{B. SWE-agent, checkpoint placement and trimming}} \\
Tail checkpoint only$^{\dagger}$ & 55.0 & 0 & 69.9 & 20.5 & 23.6 & 4,738 \\
\addlinespace[2pt]
\multicolumn{7}{@{}l}{FlashStates + \sys{} admission} \\
\quad Without trimming & 47.3 & 0 & 45.8 & 14.0 & 2.1 & 4,649 \\
\quad With trimming & 53.7 & 0 & 46.7 & 14.2 & 3.0 & \textbf{4,228} \\
\addlinespace[2pt]
\multicolumn{7}{@{}l}{\sys{}} \\
\quad Without trimming & 40.2 & 0 & 39.3 & 8.6 & 0.4 & 4,459 \\
\quad With trimming (\textbf{full}) & 56.3 & 0 & 40.8 & 10.1 & 0.4 & \textbf{3,783} \\
\bottomrule
\end{tabular*}
\par\smallskip
\parbox{\columnwidth}{\footnotesize $^{\dagger}$Seed~96 only; matched \sys{} takes 3,494\,s with $G_{\mathrm{ckpt}}=0.39$\,pp. Bold marks the best time in each group.}
\vspace{-0.10in}
\end{table}

\paragraph{Persistent accounting and physical protection.}
On OpenHands with tool waits (Table~\ref{tab:ablation}, Panel~A), the persistent ledger cuts mean live concurrency from $106.7$ to $53.6$ sessions, reducing $G_{\mathrm{KV}}$ from $37.1$ to $20.8\text{ pp}$ and makespan from $4{,}079$ to $3{,}498\,\mathrm{s}$. Warm-first priority eliminates all $592$ waiting-chain teardowns, and the asymmetric shield in~\eqref{eq:shield} blocks cold overwrites, cutting $G_{\mathrm{KV}}$ to $10.6\text{ pp}$, slashing follow-up p95 TTFT $6.3\times$ ($18.3 \to 2.89\,\mathrm{s}$), and shortening makespan by $26.9\%$ overall ($2{,}983\,\mathrm{s}$).

\paragraph{Why protection must be asymmetric.}
Applying the same shield symmetrically to warm turns improves hit rate by only $0.7\text{ pp}$ ($84.9\% \to 85.6\%$) while increasing scheduling deferrals $2.8\times$ ($425 \to 1{,}169$), raising follow-up p95/p99 TTFT to $3.67 / 110.1\,\mathrm{s}$, and lengthening makespan by $2.7\%$ (Table~\ref{tab:mech_iso}).

\begin{figure*}[t]
\centering
\includegraphics[width=\textwidth]{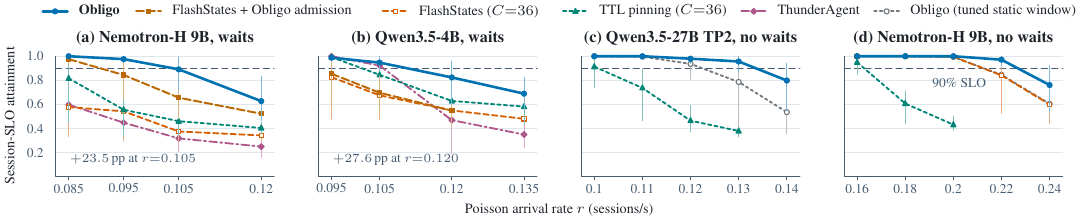}
\vspace{-0.16in}
\caption{\textbf{\sys{} lifts online Session-SLO attainment across models and arrival rates without retuning.} Mean and min--max range across three seeds on all four panels; dashed line marks $90\%$ attainment ($T_1 \le 120\,\mathrm{s}$, $\ge 95\%$ follow-ups $\le 10\,\mathrm{s}$). Callouts in (a)--(b) mark attainment gains over FlashStates + \sys{} admission; Table~\ref{tab:app_open} reports mean peak goodput.}
\label{fig:openloop}
\vspace{-0.10in}
\end{figure*}

\subsection{Checkpoint Placement and Trimming}
\label{sec:fork_eval}

\paragraph{Capturing edited prefixes and trading prefill for concurrency.}
On SWE-agent with tool waits, retaining only the tail checkpoint leaves $G_{\mathrm{ckpt}}{=}23.6\text{ pp}$ ($4{,}738\,\mathrm{s}$ on Seed~96; Table~\ref{tab:ablation}, Panel~B), whereas fork capture cuts $G_{\mathrm{ckpt}}$ $60\times$ to $0.39\text{ pp}$ ($3{,}494\,\mathrm{s}$). \sys{} achieves a $9.6$-token offline MAE and finishes within $0.3\%$ of a next-edit oracle, whereas predicting a token offset increases makespan by $24.7\%$ (Tables~\ref{tab:pred_offline}--\ref{tab:pred_gpu}). Holding placement fixed (Table~\ref{tab:ablation}, Panel~B), selective trimming adds $3.6\%$ uncached prefill ($39.34 \to 40.75\mathrm{M}$) to expand live concurrency by $40.1\%$ ($40.2 \to 56.3$) and cut makespan by $15.2\%$ ($4{,}459 \to 3{,}783\,\mathrm{s}$; $-9.1\%$ on FlashStates + \sys{} admission). Together with Panel~A, \sys{} improves completion time by adjusting concurrency in opposite directions across regimes.

\paragraph{Safe-side quantiles under variable edit windows.}
On OpenHands Token-Budget Mask (Table~\ref{tab:pred_dir}), raising the rank quantile from $q{=}0.50$ to $0.90$ or $1.00$ lowers edit overshoot from $45.2\%$ to $21.6\%$ or $16.6\%$, cutting follow-up p95 TTFT by $26.5\text{--}29.0\%$ under tool waits while $q{=}1.00$ reduces uncached prefill by $9.4\%$.

\subsection{Online Goodput and Workload Shifts}
\label{sec:openloop}

\paragraph{Online goodput and bursts.}
Under tool waits, \sys{} improves mean peak Session-SLO goodput over FlashStates + \sys{} admission by $14.2\%$ on Nemotron-H 9B and $30.7\%$ on Qwen3.5-4B ($+37\text{--}94\%$ over external baselines; Figure~\ref{fig:openloop}, Table~\ref{tab:app_open}). At $r{=}0.120\,\mathrm{sess/s}$ on Qwen3.5-4B, $546$ of $660$ sessions receive their first token within $120\,\mathrm{s}$ under \sys{} versus $362$ under FlashStates + \sys{} admission ($544$ vs.\ $362$ meeting the full SLO), cutting server queueing and execution time per session by $2.3\times$ ($3.7\text{--}7.6\times$ vs.\ external baselines; Appendix~\ref{app:openloop}). \sys{} also leads both no-wait settings (Figure~\ref{fig:openloop}c--d) and holds follow-up p95 TTFT at $1.35\,\mathrm{s}$ during 3-phase traffic bursts and $1.25\,\mathrm{s}$ afterward (Figure~\ref{fig:burst}).

\begin{table}[t]
\caption{\textbf{\sys{} leads on both SLOs under workload shifts.} Single uninterrupted Qwen3.5-4B server shifting SWE-agent $\to$ OpenHands $\to$ SWE-agent without retuning. Phase~2 reports standard SLO attainment for OpenHands arrivals; all rates are percentages.}
\label{tab:ns_main}
\centering
\scriptsize
\setlength{\tabcolsep}{1.4pt}
\renewcommand{\arraystretch}{1.04}
\begin{tabular*}{\columnwidth}{@{\extracolsep{\fill}}lrrrrrr@{}}
\toprule
& & \multicolumn{3}{c}{SLO attainment $\uparrow$} & & Follow-up \\
\cmidrule(lr){3-5}
Policy & Completed & Standard & Strict & Phase 2 & $H_{\mathrm{hyb}}$ & TTFT p95 (s) $\downarrow$ \\
\midrule
\multicolumn{7}{@{}l}{\emph{External baselines}} \\
ThunderAgent & 67.5 & 30.6 & 16.4 & 13.5 & 37.8 & 47.66 \\
CONCUR & 90.7 & 38.8 & 37.0 & 35.7 & 58.7 & 12.63 \\
\midrule
\multicolumn{7}{@{}l}{\emph{\sys{} and component controls}} \\
FlashStates$^{*}$ & 89.3 & 53.7 & 51.3 & 60.2 & 61.6 & 2.04 \\
12 sessions & 95.1 & 51.8 & 50.2 & 54.5 & 70.5 & \textbf{1.45} \\
20 sessions & 91.0 & 54.6 & 48.3 & 62.0 & 59.9 & 3.10 \\
36 sessions & 80.0 & 48.6 & 42.7 & 50.4 & 47.8 & 7.13 \\
56 sessions & 76.9 & 48.8 & 42.3 & 52.0 & 43.8 & 8.93 \\
72 sessions & 76.7 & 46.9 & 41.6 & 47.2 & 43.0 & 10.99 \\
\textbf{\sys{}} & \textbf{95.9} & \textbf{59.9} & \textbf{58.3} & \textbf{76.1} & 69.2 & 1.67 \\
\bottomrule
\end{tabular*}
\par\smallskip
\parbox{\columnwidth}{\footnotesize $^{*}$Uses \sys{} admission; session counts denote fixed limits on the \sys{} backend. Table~\ref{tab:app_ns} reports all 13 systems, and Figure~\ref{fig:nonstationary} compares policies on the same backend.}
\vspace{-0.10in}
\end{table}

\paragraph{Workload shifts.}
On an uninterrupted SWE-agent $\to$ OpenHands $\to$ SWE-agent stream without retuning, the best fixed limit on our backend flips from $20$ sessions under the standard SLO to $12$ under the strict SLO. \sys{} beats these respective optima by $5.3$ and $8.1\text{ pp}$ (leading on every seed; Tables~\ref{tab:ns_main} and~\ref{tab:app_ns}), exceeds all external systems by $11.8\text{--}29.3\text{ pp}$ ($16.7\text{--}41.9\text{ pp}$ strict), lifts OpenHands overload attainment from $62.0\%$ ($C{=}20$) to $76.1\%$, and completes $195$ of $227$ Phase-3 arrivals ($85.9\%$) by drain end versus $73\text{--}160$ across external baselines and $C \ge 20$.

\subsection{Live Agent Tasks}
\label{sec:sensitivity}

\paragraph{Standard tasks.}
On $\tau^2$-Bench, each model response shapes the next tool call and prompt. Across $984$ runs per system, \sys{} achieves the lowest p95 call latency on both Airline ($45.3\,\mathrm{s}$) and Retail ($62.4\,\mathrm{s}$, $22.3\text{--}35.0\%$ below external baselines, including the highest-throughput baseline, TTL pinning at $C{=}36$) at comparable task rewards (Table~\ref{tab:live_tau2}).

\paragraph{Rolling observation masking.}
Masking all but the two latest tool outputs on Retail ($684$ runs per system) repeatedly invalidates prior tail checkpoints. Relative to \sys{} without fork capture, fork capture cuts coupled recovery loss by $60\%$ ($8.22 \to 3.25\text{ pp}$, accounting for $89\%$ of the $+5.6\text{-point}$ reuse gain), lowers uncached prefill from $9.96$ to $7.68\mathrm{M}$ tokens, and cuts mean wall time by $15\%$ ($1{,}412 \to 1{,}201\,\mathrm{s}$), achieving the highest throughput ($27.7\mathrm{k}\,\mathrm{tok/s}$) and lowest p95 call latency ($68.6\,\mathrm{s}$) at comparable rewards (Table~\ref{tab:live_masked}).

\section{Related Work}
\label{sec:related}

\paragraph{Cache and session admission.}
Hybrid-model systems reduce state overhead via approximate reconstruction \citep{liu2026suffixreplay} or SSD tiering \citep{pan2026histate}, while FlashStates \citep{li2026flashstates} groups each recurrent checkpoint with its supporting KV pages for cache admission and eviction. On attention-only models, HAServe \citep{qu2026haserve} plans request admission and KV retention from visible demand. \sys{} extends admission accounting to the recovery obligations of sessions awaiting follow-up turns.

\paragraph{Memory demand during tool waits.}
Atop prefix-caching engines \citep{kwon2023vllm,zheng2024sglang,gao2024cachedattention}, agent schedulers regulate concurrency via eviction feedback in CONCUR \citep{chen2026concur}, token budgets in Gateway Budgeter \citep{huang2026bursts}, or peak-context reservations in Basin \citep{lu2026basin}; across tool delays, Continuum \citep{li2025continuum} and MORI \citep{xia2026mori} pin KV pages for bounded durations, whereas ThunderAgent \citep{kang2026thunderagent} discounts waiting footprints over time. \sys{} maintains a waiting session's recovery charge across eviction while allowing high-reuse turns to reclaim softly protected pages.

\paragraph{Checkpoint placement and context edits.}
Sparse Prefix Caching \citep{shirokikh2026sparse} selects checkpoint spacing via offline dynamic programming, Marconi \citep{pan2025marconi} retains checkpoints at high-utility branch points, and Tandem \citep{chen2026tandem} saves checkpoints after observed divergence. \sys{} predicts upcoming edit boundaries from recent message ranks and trims obsolete suffixes to convert interior checkpoints into admission capacity.

\section{Discussion and Conclusion}
\label{sec:conclusion}

\sys{} governs hybrid agent serving through dynamic obligation chains rather than physical cache residency. With one admission policy across Gated DeltaNet and \mbox{Mamba-2} backends without per-workload tuning, \sys{} shortens batch completion time, improves steady-state online goodput, raises SLO attainment under workload shifts, and lowers live agent tail latency. Under sustained overload, admission gating trades initial queue delay for responsive in-session execution instead of cache thrashing; selective suffix trimming targets recurring context edits (falling back to full retention under irregular edits) on backends with interior checkpoint export, currently implemented for GDN.

Beyond these system gains, our results point to a broader principle for stateful agent serving. Accounting for waiting sessions' recovery obligations curbed concurrency to avoid costly recomputation on tool-wait-heavy workloads, whereas trimming low-value suffixes traded bounded extra prefill for higher concurrency on edit-heavy workloads---shortening completion time in both regimes (Table~\ref{tab:ablation}). Under a fixed memory budget, choosing how much state to retain per session is itself a form of concurrency control.

\clearpage
\section*{Impact Statement}
This paper presents algorithms and systems mechanisms for memory management and request scheduling in hybrid language model inference servers. By reducing redundant prompt recomputation during multi-turn agent execution, the proposed methods lower GPU energy consumption and latency per completed task without altering model weights or training data. We do not foresee specific negative societal consequences beyond those shared generally by efficient LLM serving infrastructure.

\bibliography{refs}
\bibliographystyle{icml2026}

\newpage
\appendix
\onecolumn
\section{Analysis, Implementation, and Baselines}
\label{app:proofs}

\subsection{Recovery Cost and Admission}
\begin{proof}[Proof of Proposition~\ref{prop:model}]
(i) \textbf{Eviction.} An attention-only model can reuse the first $M-1$ KV pages after losing the last one, so it recomputes $B$ tokens. In a hybrid model, losing either the final KV page or any page of the tail checkpoint rules out reuse at $c$ by~\eqref{eq:hit}. Let $p$ be the preceding checkpoint, or $0$ if there is none. Reuse can reach at most $p$, so recomputation costs at least $c-p=\Delta p$ tokens. With only the tail checkpoint, the cost is $MB$, a factor of $M$ higher.

(ii) \textbf{Admission.} Each chain occupies $w=M+gK$ pages, so the pool holds $N^\star(g,K)=\lfloor\Bpool/w\rfloor$ complete chains. The controller charges an average of $[(1-\alpha)+\alpha\bar\delta]\widehat w$ pages per session. The budget thus admits $\theta\Bpool/([1-\alpha(1-\bar\delta)]\widehat w)$ sessions. Their combined demand relative to capacity is
\[
\rho=\frac{\theta}{1-\alpha(1-\bar\delta)}\cdot\frac{M+gK}{\widehat w}.
\]
With $\widehat w=w$ and $\bar\delta<1$, demand exceeds capacity when $\alpha>(1-\theta)/(1-\bar\delta)$. Counting only KV pages multiplies $\rho$ by $1+gK/M$.

(iii) \textbf{Trimming.} Dropping the tail reduces the charge from $M+2g$ to $\lceil p/B\rceil+g$ pages. For $d<c$, the tail is already unusable, so trimming costs nothing. For $d\ge c$, reuse falls from $c$ to $p$. The expected increase in placement loss is therefore $(c-p)\Pr(d\ge c\mid p,c)$.
\end{proof}

\paragraph{Pressure under time-decayed accounting.}
ThunderAgent assigns a waiting session weight $2^{-u}$ after $u$ seconds. A wait of length $\gamma W$ therefore counts as $\int_0^{\gamma W}2^{-u}\,du=(1-2^{-\gamma W})/\ln 2$ seconds at full weight. Adding the mean compute time $T_0$ to both durations gives the actual and charged time per turn. The ratio of their means yields the first factor in~\eqref{eq:acrit} at $\theta=1$. With one checkpoint and token-based accounting, we obtain
\[
\rho_{\mathrm{TA}}(g_{\mathrm{eff}},\gamma)
=\left(1+\frac{g_{\mathrm{eff}}}{M}\right)
\frac{T_0+\gamma\mathbb{E}[W]}{T_0+\mathbb{E}[1-2^{-\gamma W}]/\ln 2}.
\]
For the sweep in \S\ref{sec:corroboration}, we use $T_0=6.87\,\mathrm{s}$ from the run without tool waits, a mean of $M=36.64$ KV pages per prompt, and the empirical CacheWise wait distribution ($\mathbb{E}[W]=21.63\,\mathrm{s}$). These inputs give $\rho_{\mathrm{TA}}$ from $1.08$ to $4.69$ across the 14 settings.

\paragraph{The ledger during a tool wait.}
When the allocator overwrites a waiting session's page, the old contents lose protection but the page entry stays in $C_s$. The session therefore keeps its charge $|C_s|$ until it returns or the tracking horizon expires. Equation~\eqref{eq:wdoor} counts additional resident pages on earlier branches separately in $n_{\mathrm{tip}}$.

\begin{proposition}[Protection within a scheduling step]
\label{prop:shield}
In a normal pass of Algorithm~\ref{alg:obligo}, let $F=\Bpool-\Dexec-S_0\ge 0$ be the initial number of unprotected pages available for allocation, with $S_0=\nsoft$ fixed. Suppose the allocator uses these pages first and $\Delta(r)$ covers each request's allocations in the step. Warm turns with total demand $\Delta_{\mathrm{warm}}$ can displace at most $\max\{0,\Delta_{\mathrm{warm}}-F\}$ softly protected pages. If the pass admits any cold turn or new session, the entire batch fits in the unprotected pages.
\end{proposition}
\begin{proof}
Warm turns go first and can reach protected pages only after exhausting $F$. The last cold turn or new session admitted must pass~\eqref{eq:shield} with all earlier admissions included in $D$. Thus the batch's total incremental demand is at most $\Bpool-S_0-\Dexec=F$.
\end{proof}

\paragraph{Expected placement loss.}
Suppose a selected checkpoint $\pdiv$ satisfies $0\le d-\pdiv\le b$ with probability at least $1-\epsilon$. On this event $a_{\mathcal K}(d)\ge\pdiv$, so at most $b$ shared tokens need recomputation. In the remaining cases the cost is at most the maximum prompt length $L_{\max}$. Hence $\mathcal R_{\mathrm{place}}(\mathcal K)\le (1-\epsilon)b+\epsilon L_{\max}$.

\begin{proof}[Derivation of~\eqref{eq:marginal_shift}]
Condition on the observed history and an interior edit $d<c_t$. By~\eqref{eq:discont_loss}, a checkpoint at $p$ saves $p$ tokens exactly when $d\ge p$. Moving to $p'<p$ changes expected reuse by
\[
p'\Pr(d\ge p')-p\Pr(d\ge p)
=p'\Pr(p'\le d<p)-(p-p')\Pr(d\ge p).
\]
The earlier checkpoint reduces expected loss precisely when the first term exceeds the second, as in~\eqref{eq:marginal_shift}.
\end{proof}

\begin{proposition}[Reuse after trimming]
\label{prop:trim}
Suppose Algorithm~\ref{alg:pred} trims the turn-$t$ chain to $p^\star$. If the next prompt shares $d\ge p^\star$ prefix tokens with $x_{s,t}$ and the corresponding KV prefix and recurrent checkpoint remain resident, then $h_{s,t+1}\ge p^\star$. Relative to the untrimmed chain, this adds at most $\min(d,c_t)-p^\star$ prefill tokens.
\end{proposition}
\begin{proof}
Trimming removes $|C_s|-|C_s^{\mathrm{trim}}|$ pages from the ledger and leaves their cached contents available for reuse. The retained prefix and checkpoint satisfy~\eqref{eq:hit} at $p^\star$, while the original chain can supply at most $\min(d,c_t)$ tokens. Subtracting gives the bound.
\end{proof}

\subsection{Scheduling and Checkpoint Management}
\label{app:pasm}

\paragraph{Page accounting.}
At each scheduling step, \sys{} checks the recorded page identifiers and content hashes against the cache. It counts queued hits and recently released chains first, then adds the distinct pages protected on earlier branches that these sets do not already cover. This last count is $n_{\mathrm{tip}}$ in~\eqref{eq:wdoor}.

\paragraph{Scheduling under pressure.}
A cold turn waiting for $120\,\mathrm{s}$ can bypass admission checks. If the GPU would otherwise sit idle, the scheduler can dispatch a pending request. On Nemotron-H, when fewer than $2g$ pages are free, \sys{} can release pins from the newest sessions first. Across the four workloads in Table~\ref{tab:escapes}, we observed no queued-hit teardowns or emergency pin releases.

\begin{table}[!ht]
\caption{Page demand and scheduling events across $83{,}003$ requests ($12$ \sys{} runs, three seeds per workload). Only returning turns enter the warm and cold groups. Failed checks count each step in which a cold turn fails~\eqref{eq:shield} despite meeting the execution budget.}
\label{tab:escapes}
\centering
\small
\begin{tabular*}{\textwidth}{@{\extracolsep{\fill}}lrrrrrrrr@{}}
\toprule
& & \multicolumn{2}{c}{Returning turns} & \multicolumn{2}{c}{Median pages} & \multicolumn{3}{c}{Scheduling events} \\
\cmidrule(lr){3-4}\cmidrule(lr){5-6}\cmidrule(l){7-9}
Workload & Requests & Warm & Cold & Warm & Cold & Failed checks & Age bypasses & Idle bypasses \\
\midrule
OpenHands, waits & 18,348 & 15,331 & 2,357 & 5 & 32 & 39,108 & 207 & 0 \\
SWE-agent, waits & 26,393 & 15,945 & 9,848 & 8 & 16 & 13,758 & 10 & 0 \\
Mix, waits & 21,669 & 11,254 & 9,755 & 8 & 14 & 0 & 38 & 0 \\
OpenHands, no waits & 16,593 & 15,987 & 6 & 4 & 24 & 0 & 0 & 10 \\
\bottomrule
\end{tabular*}
\par\smallskip\raggedright\footnotesize
We classify turns by the prefix hit at arrival. For each turn we count the KV pages for the uncached prompt suffix plus one checkpoint, $\lceil (L-h)/B\rceil+g$, using the realized hit $h$.
\end{table}

\paragraph{Adaptive checkpoint gating and state release.}
Under memory pressure on GDN, \sys{} suppresses low-value optional checkpoints (recent message starts, block boundaries, and partial-block tails) and releases unexported intermediate states as soon as a deeper state is available. At each returning turn, \sys{} measures evicted KV tokens within the block-aligned prefix shared with the session's last two prompts (using KV hits so skipped checkpoints do not register as evictions); when the exponentially smoothed missing fraction (weight $0.05$) exceeds $4\%$ (deactivating below $2\%$), it estimates the refault cost $\lambda$ in tokens per allocated page over the last $256$ returning turns. Each candidate type $k$ tracks its marginal token savings over the next deepest alternative, smoothed within the session and blended with the global mean (weight $4$); under active pressure, exporting type $k$ requires estimated savings above $3 g_k \lambda$ ($g_k = g$ for interior checkpoints and $g + 1$ for partial-block tails, falling back to the last full block boundary otherwise). On Nemotron-H, if an allocation fails for a running request, the scheduler releases retained historical states from the newest sessions and retries before preempting execution.

\begin{table}[!ht]
\caption{Default settings for admission and checkpoint management.}
\label{tab:params}
\centering
\small
\begin{tabular*}{\textwidth}{@{\extracolsep{\fill}}lp{0.25\textwidth}p{0.48\textwidth}@{}}
\toprule
Setting & Default & Use \\
\midrule
Admission limits & $\theta_a=0.75$, $\theta_d=0.85$, $\theta_p=0.93$ & Reserve room for growth, cap the ledger, and limit step demand, respectively. \\
Return horizon $\tau$ & 80th percentile, $2$--$60\,\mathrm{s}$ & Use the last 512 return gaps. Start at $2\,\mathrm{s}$ and update every $5\,\mathrm{s}$ after 32 observations. \\
Warm turns & Arrival hit $\ge 50\%$ & Classify returning turns by the fraction of the prompt cached at arrival. \\
Trimming & Edit rate $>50\%$ & Use the last eight transitions and require the last evaluated prediction to fall at or before the edit. \\
Message checkpoints & Two recent starts & Consider message starts at least 256 tokens before the tail. \\
\bottomrule
\end{tabular*}
\end{table}

\paragraph{Trace replay and open-loop arrivals.}
Trace replay caps outputs at $1{,}024$ tokens and ends a session when its prompt reaches $32{,}767$ tokens. With tool waits, Poisson arrivals dispatch up to $220$ sessions per seed over $2{,}400\,\mathrm{s}$, followed by a $2{,}700\,\mathrm{s}$ drain. Without waits, these intervals are $1{,}500$ and $1{,}200\,\mathrm{s}$. In the burst experiment, the arrival rate rises from $0.095$ to $0.240$ sessions/s at $400\,\mathrm{s}$ and returns to $0.095$ at $750\,\mathrm{s}$. Arrivals stop at $1{,}750\,\mathrm{s}$, followed by a $2{,}100\,\mathrm{s}$ drain.

\subsection{Baselines and Controls}
\label{app:backends}

\paragraph{Shared engine.}
All vLLM systems use version~0.31 on eight NVIDIA A800-80GB GPUs ($16$-token hash grid, FP32 recurrent states, split single-query FA2) with identical block release ordering and queued-hit protection~\citep{vllm48485,vllm57111}: Qwen3.5-4B ($24$ GDN + $8$ FA layers; $\Bpool{=}1{,}837$ pages at $0.5$ memory utilization with waits and $1{,}345$ at $0.4$ without waits), Qwen3.5-9B ($0.5$ utilization on live $\tau^2$-Bench, $\Bpool{=}1{,}277$), Qwen3.5-27B (TP2 at $0.9$ utilization, $\Bpool{=}1{,}748$), and Nemotron-H 9B (Mamba-2 + $4$ FA layers; $0.6$ utilization, $\Bpool{=}1{,}460$). The engine supports block-aligned GDN checkpoints on Qwen3.5~\citep{vllm65186} and chunk-end Mamba-2 checkpoints on Nemotron-H. Table~\ref{tab:backends} describes how \sys{} also exports interior GDN checkpoints.

\paragraph{TTL pinning.}
With tool waits, both TTL pinning and FlashStates at $C=36$ set the pin duration to the 80th percentile of recent return intervals, clipped to $[2,300]\,\mathrm{s}$. Without tool waits and on live local-tool tasks, the duration is $2\,\mathrm{s}$. ThunderAgent uses a $2\,\mathrm{s}$ guard alongside its time-decayed admission policy.

\paragraph{Tuned static window.}
This control uses the \sys{} cache with a fixed session limit and a working-set budget of $90\%$ of the pool. We tested limits of 16, 24, 36, 48, and 64 sessions on ten development settings without tool waits. The 36-session window minimized the mean makespan gap to each setting's best tested window ($3.8\%$).

\paragraph{FlashStates.}
We implement FlashStates~\citep{li2026flashstates} on the shared engine. A recovery unit $u$ spans token offsets $a$ to $b$ and occupies $s(u)$ pages. Its eviction score is
\[
H(u)=\mathrm{clock}+\frac{(b-a)[1+\beta(a+b)/2]}{s(u)}.
\]
We use $\beta=1.6\times10^{-5}$ for Qwen3.5-4B and 9B, $7.3\times10^{-6}$ for Qwen3.5-27B, and $4.6\times10^{-6}$ for Nemotron-H 9B. Table~\ref{tab:fs_port} summarizes how the engine manages these units.

\begin{table}[!ht]
\caption{FlashStates on the shared vLLM engine.}
\label{tab:fs_port}
\centering
\small
\begin{tabular*}{\textwidth}{@{\extracolsep{\fill}}lp{0.74\textwidth}@{}}
\toprule
Mechanism & Implementation \\
\midrule
Checkpoint export & Qwen3.5 saves prompt-end and block-boundary states, with additional message checkpoints on SWE-agent. Nemotron-H saves states at chunk ends and prompt tails. \\
Eviction order & The engine evicts orphans first, then internal units, then leaves, favoring low scores within each group. Only leaf evictions advance the clock. Non-branch leaves lose leaf priority after $60\,\mathrm{s}$ of inactivity. \\
Branch protection & A unit retains leaf priority if it has multiple hits, multiple live children, or descendants that diverge immediately after its prefix. On eviction, the parent inherits the live children. \\
Cache admission & If the free queue starts with cached data, the engine compares a released unit with the lowest live score. A lower-scoring unit loses its cache entries and its pages move to the front of the queue. \\
\bottomrule
\end{tabular*}
\end{table}

\section{Checkpoint Placement under Context Edits}
\label{app:predictor}

Under fixed-window masking, edits often recur at the same message rank even as their token offsets change. On SWE-agent, \sys{} and a token-based predictor both trim on about $87\%$ of large edits, yet their mean placement errors are $9.6$ and $1{,}495.6$ tokens, respectively (Table~\ref{tab:pred_offline}).

\paragraph{Offline replay.}
In this replay, \sys{} runs Algorithm~\ref{alg:pred} at $q=0.50$ (requiring the previous predicted offset $p$ to land within one page before $d$, $0\le d-p<B$; on fixed-rank SWE-agent, all $q\in[0.5,1]$ select the same rank). \emph{Last rank} uses only the latest observed edit rank. \emph{Token offset} chooses a distance from the prompt end that maximizes expected prefix reuse over the last $256$ observed edit distances. All three trim only when edits account for a majority of recent transitions, while \emph{Next-edit oracle} rounds the true next edit boundary down to the $16$-token grid.

\begin{table}[!ht]
\caption{Offline replay under fixed-window masking. We count a trim as a true positive if the next prompt replaces more than one page ($L-d>B$, $B=528$). We measure mean absolute error (MAE) on these true positives.}
\label{tab:pred_offline}
\centering
\small
\begin{tabular*}{\textwidth}{@{\extracolsep{\fill}}lrrrrrr@{}}
\toprule
 & \multicolumn{2}{c}{Trim decisions} & \multicolumn{2}{c}{Placement} & \multicolumn{2}{c}{Cost and savings}\\
\cmidrule(lr){2-3}\cmidrule(lr){4-5}\cmidrule(l){6-7}
Predictor & Precision (\%) & Recall (\%) & MAE (tokens) & Early (\%) & Extra prefill (\%) & KV saved (\%)\\
\midrule
\multicolumn{7}{@{}l}{\emph{SWE-agent (200 sessions, $87.6\%$ large edits)}}\\
Token offset & 96.5 & 86.7 & 1,495.6 & 47.55 & 8.668 & 62.2\\
Last rank & 96.5 & 86.8 & 9.6 & 0.06 & 0.091 & 72.9\\
\textbf{\sys{}} & 96.6 & 86.7 & 9.6 & 0.04 & 0.086 & 72.9\\
\cmidrule{1-7}
Next-edit oracle & 100.0 & 100.0 & 7.6 & 0.00 & 0.068 & 100.0\\
\midrule
\multicolumn{7}{@{}l}{\emph{OpenHands-Mask (50 sessions, $90.4\%$ large edits)}}\\
Token offset & 99.4 & 95.5 & 2,541.4 & 41.58 & 5.531 & 72.2\\
Last rank & 99.4 & 95.5 & 8.6 & 0.48 & 0.266 & 93.5\\
\textbf{\sys{}} & 99.5 & 93.6 & 8.5 & 0.42 & 0.222 & 91.8\\
\cmidrule{1-7}
Next-edit oracle & 100.0 & 100.0 & 7.5 & 0.00 & 0.046 & 100.0\\
\bottomrule
\end{tabular*}
\par\smallskip\raggedright\footnotesize
Early counts trims more than one page before $d$ as a share of all transitions. Extra prefill estimates shared tokens lost to trimming and grid rounding as a share of next-prompt tokens. KV saved is the fraction of obsolete KV pages removed from the plan.
\end{table}

\paragraph{End-to-end performance.}
On SWE-agent with tool waits, \sys{} finishes within $0.3\%$ of the next-edit oracle. Keeping the suffix improves the hit rate but reduces concurrency and increases makespan by $17.9\%$ (Tables~\ref{tab:ablation} and~\ref{tab:pred_gpu}).

\begin{table}[!ht]
\caption{SWE-agent with tool waits on Qwen3.5-4B. We report mean $\pm$ standard deviation for makespan and the change in mean makespan relative to \sys{}.}
\label{tab:pred_gpu}
\centering
\small
\begin{tabular*}{\textwidth}{@{\extracolsep{\fill}}lrrrrr@{}}
\toprule
Policy & $H_{\mathrm{hyb}}$ (\%) & $G_{\mathrm{ckpt}}$ (pp) & Prefill (M tokens) & Makespan (s) & Change (\%)\\
\midrule
Token offset & 39.2 & 12.54 & 54.04 & $4{,}718\pm445$ & $+24.7$\\
\sys{} without trimming & 55.7 & 0.35 & 39.34 & $4{,}459\pm429$ & $+17.9$\\
\textbf{\sys{}} & 54.2 & 0.40 & 40.75 & $3{,}783\pm341$ & ref.\\
\midrule
Next-edit oracle & 54.7 & 0.39 & 40.25 & $3{,}773\pm422$ & $-0.3$\\
\bottomrule
\end{tabular*}
\end{table}

\paragraph{When to stop trimming.}
None of the three online policies trims on any of the $5{,}398$ append-only OpenHands transitions. To test how quickly they adapt, we switch $88$ SWE-agent sessions to ten synthetic append-only turns after the first ten prompts. The median delay before trimming stops is one turn for \sys{} and four for both alternatives.

On SWE-Summary ($24.5\%$ large edits), \sys{} trims $7$ times in $5{,}616$ offline transitions, compared with $746$ for Last rank. In the end-to-end run with tool waits (Seed~96), \sys{} trims $4$ times versus $229$ and lowers uncached prefill from $25.7$ to $25.0$ million tokens. Of the $200$ sessions, $145$ finish earlier with \sys{}.

\paragraph{Variable edit windows.}
Under a $3\mathrm{K}$-token observation budget, the number of retained messages changes across turns. We compare quantiles in Algorithm~\ref{alg:pred} with identical rounding and validation. With waits, $q=0.90$ gives the lowest follow-up p95 time to first token (TTFT), while $q=1.00$ minimizes prefill (Table~\ref{tab:pred_dir}).

\begin{table}[!ht]
\caption{OpenHands with token-budget masking ($220$ sessions). Among edits with a prediction, overshoot is the fraction with $\pdiv>d$. Prefill is in millions of tokens, TTFT is the follow-up p95, and all times are in seconds.}
\label{tab:pred_dir}
\centering
\small
\setlength{\tabcolsep}{3pt}
\begin{tabular*}{\textwidth}{@{\extracolsep{\fill}}lrrrrrrrrrrrr@{}}
\toprule
& & \multicolumn{6}{c}{With tool waits} & \multicolumn{5}{c}{Without tool waits}\\
\cmidrule(lr){3-8}\cmidrule(l){9-13}
Placement & Overshoot & $H_{\mathrm{hyb}}$ & $G_{\mathrm{ckpt}}$ & Prefill & TTFT & \multicolumn{2}{c}{Completion} & $H_{\mathrm{hyb}}$ & $G_{\mathrm{ckpt}}$ & Prefill & TTFT & Makespan\\
 & (\%) & (\%) & (pp) & (M) & (s) & p50 & p95 & (\%) & (pp) & (M) & (s) & (s)\\
\midrule
Tail only & N/A & 61.05 & 12.98 & 42.09 & 9.67 & 1,692 & 2,992 & 78.58 & 8.80 & 23.14 & 2.33 & 1,854\\
$q=0.50$ & 45.2 & 68.67 & 7.56 & 33.86 & 7.16 & 1,540 & 2,727 & 80.51 & 7.41 & 21.06 & \textbf{2.27} & 1,779\\
$q=0.90$ & 21.6 & 71.06 & 5.82 & 31.27 & \textbf{5.08} & 1,458 & \textbf{2,580} & 80.86 & 7.01 & 20.68 & 2.42 & 1,769\\
$q=1.00$ & \textbf{16.6} & \textbf{71.63} & \textbf{5.44} & \textbf{30.66} & 5.26 & \textbf{1,454} & 2,586 & \textbf{81.21} & \textbf{6.66} & \textbf{20.31} & 2.41 & \textbf{1,737}\\
\bottomrule
\end{tabular*}
\end{table}

\clearpage
\section{Closed-Loop Performance and Ablations}
\label{app:closed}

\begin{table}[!ht]
\caption{Per-seed batch makespans (Seeds 96--98), run-level mean $\pm$ standard deviation, realized hybrid hit rates $H_{\mathrm{hyb}}$, recovery-loss decompositions $(G_{\mathrm{KV}}, G_{\mathrm{ckpt}})$, and uncached prefill volumes across all four core closed-loop workloads. Bold marks the shortest mean makespan per workload.}
\label{tab:app_closed}
\centering
\footnotesize
\setlength{\tabcolsep}{3.0pt}
\renewcommand{\arraystretch}{1.035}
\begin{tabular*}{\linewidth}{@{\extracolsep{\fill}}lrrrrrrrr@{}}
\toprule
& \multicolumn{4}{c}{Batch makespan by seed (s)} & \multicolumn{4}{c@{}}{Prefix reuse and recovery loss} \\
\cmidrule(lr){2-5}\cmidrule(l){6-9}
System & 96 & 97 & 98 & Mean $\pm$ SD & $H_{\mathrm{hyb}}$ (\%) & $G_{\mathrm{KV}}$ (pp) & $G_{\mathrm{ckpt}}$ (pp) & Prefill (M) \\
\midrule
\multicolumn{9}{@{}l}{\emph{OpenHands with tool waits, Qwen3.5-4B, 220 sessions ($H_{\mathrm{pot}} = 95.6\%$)}} \\
TTL pinning ($C{=}36$) & 4,392 & 3,845 & 4,258 & $4{,}165\,{\pm}\,285$ & 54.9 & 40.7 & 0.0 & 52.6 \\
ThunderAgent & 3,648 & 3,596 & 3,699 & $3{,}648\,{\pm}\,52$ & 52.1 & 43.5 & 0.0 & 55.9 \\
Gateway Budgeter & 4,888 & 4,498 & 4,455 & $4{,}614\,{\pm}\,239$ & 92.4 & 3.2 & 0.1 & 8.9 \\
FlashStates ($C{=}36$) & 4,613 & 4,702 & 4,778 & $4{,}698\,{\pm}\,83$ & 49.3 & 46.2 & 0.0 & 59.1 \\
FlashStates + Gateway Budgeter & 5,125 & 4,712 & 4,545 & $4{,}794\,{\pm}\,298$ & 69.4 & 25.6 & 0.6 & 35.7 \\
FlashStates + CONCUR & 5,148 & 4,922 & 4,085 & $4{,}718\,{\pm}\,560$ & 49.4 & 46.2 & 0.0 & 59.1 \\
FlashStates + \sys{} admission & 3,165 & 3,914 & 3,724 & $3{,}601\,{\pm}\,389$ & 77.0 & 15.8 & 2.8 & 26.9 \\
Persistent ledger & 3,458 & 3,668 & 3,369 & $3{,}498\,{\pm}\,154$ & 74.5 & 20.8 & 0.3 & 29.7 \\
Persistent ledger + warm-first & 3,158 & 3,482 & 3,502 & $3{,}381\,{\pm}\,193$ & 76.7 & 18.7 & 0.2 & 27.2 \\
\sys{} (tuned static window) & 2,834 & 3,003 & 3,208 & $3{,}015\,{\pm}\,187$ & 83.6 & 11.8 & 0.2 & 19.1 \\
\textbf{\sys{}} & 2,824 & 3,224 & 2,902 & $\mathbf{2{,}983\,{\pm}\,212}$ & 84.9 & 10.6 & 0.2 & 17.6 \\
\midrule
\multicolumn{9}{@{}l}{\emph{SWE-agent with tool waits, Qwen3.5-4B, 200 sessions ($H_{\mathrm{pot}} = 64.7\%$)}} \\
TTL pinning ($C{=}36$) & 3,721 & 4,486 & 4,213 & $4{,}140\,{\pm}\,388$ & 47.2 & 17.3 & 0.2 & 47.0 \\
ThunderAgent & 5,043 & 4,460 & 4,445 & $4{,}649\,{\pm}\,341$ & 34.0 & 30.6 & 0.1 & 58.7 \\
Gateway Budgeter & 4,824 & 5,133 & 5,375 & $5{,}111\,{\pm}\,276$ & 55.9 & 8.6 & 0.2 & 39.2 \\
FlashStates ($C{=}36$) & 3,865 & 5,213 & 4,716 & $4{,}598\,{\pm}\,682$ & 40.2 & 24.3 & 0.2 & 53.2 \\
FlashStates + Gateway Budgeter & 5,264 & 5,589 & 5,758 & $5{,}537\,{\pm}\,251$ & 22.7 & 29.4 & 12.6 & 68.7 \\
FlashStates + CONCUR & 4,732 & 5,532 & 5,113 & $5{,}126\,{\pm}\,400$ & 35.6 & 28.8 & 0.2 & 57.3 \\
FlashStates + \sys{} admission & 4,187 & 5,139 & 4,622 & $4{,}649\,{\pm}\,477$ & 48.5 & 14.0 & 2.1 & 45.8 \\
FlashStates + \sys{} admission + trim & 3,804 & 4,574 & 4,307 & $4{,}228\,{\pm}\,391$ & 47.4 & 14.2 & 3.0 & 46.7 \\
\sys{} without trimming & 3,984 & 4,818 & 4,574 & $4{,}459\,{\pm}\,429$ & 55.7 & 8.6 & 0.4 & 39.3 \\
\sys{} (tuned static window) & 3,550 & 4,353 & 3,920 & $3{,}941\,{\pm}\,402$ & 53.0 & 11.2 & 0.4 & 41.7 \\
\textbf{\sys{}} & 3,494 & 4,159 & 3,697 & $\mathbf{3{,}783\,{\pm}\,341}$ & 54.2 & 10.1 & 0.4 & 40.8 \\
\midrule
\multicolumn{9}{@{}l}{\emph{Mix with tool waits, Nemotron-H 9B, 220 sessions ($H_{\mathrm{pot}} = 81.9\%$)}} \\
TTL pinning ($C{=}36$) & 6,509 & 6,521 & 6,423 & $6{,}484\,{\pm}\,53$ & 50.3 & 29.1 & 2.5 & 51.0 \\
ThunderAgent & 7,166 & 8,050 & 7,951 & $7{,}722\,{\pm}\,484$ & 33.8 & 46.4 & 1.6 & 67.9 \\
Gateway Budgeter & 4,991 & 5,912 & 5,516 & $5{,}473\,{\pm}\,462$ & 63.7 & 15.9 & 2.3 & 37.2 \\
FlashStates ($C{=}36$) & 7,237 & 7,183 & 7,065 & $7{,}162\,{\pm}\,88$ & 39.5 & 39.3 & 3.1 & 62.1 \\
FlashStates + Gateway Budgeter & 6,166 & 7,205 & 6,889 & $6{,}753\,{\pm}\,533$ & 44.5 & 33.7 & 3.7 & 57.0 \\
FlashStates + CONCUR & 6,297 & 6,181 & 6,367 & $6{,}282\,{\pm}\,94$ & 54.9 & 23.9 & 3.0 & 46.3 \\
FlashStates + \sys{} admission & 4,833 & 5,580 & 5,322 & $5{,}245\,{\pm}\,380$ & 66.9 & 10.6 & 4.4 & 34.0 \\
\sys{} (tuned static window) & 5,038 & 5,219 & 5,172 & $\mathbf{5{,}143\,{\pm}\,94}$ & 68.4 & 9.0 & 4.5 & 32.5 \\
\textbf{\sys{}} & 5,502 & 5,027 & 5,324 & $5{,}284\,{\pm}\,240$ & 62.1 & 11.8 & 7.9 & 38.9 \\
\midrule
\multicolumn{9}{@{}l}{\emph{OpenHands without tool waits, Qwen3.5-4B, 200 sessions ($H_{\mathrm{pot}} = 95.6\%$)}} \\
TTL pinning ($C{=}36$) & 1,499 & 1,583 & 1,538 & $1{,}540\,{\pm}\,42$ & 83.3 & 12.0 & 0.3 & 17.6 \\
ThunderAgent & 997 & 1,006 & 985 & $996\,{\pm}\,11$ & 93.2 & 2.2 & 0.2 & 7.2 \\
Gateway Budgeter & 1,119 & 1,143 & 1,098 & $1{,}120\,{\pm}\,22$ & 93.8 & 1.7 & 0.1 & 6.5 \\
FlashStates ($C{=}36$) & 2,216 & 2,227 & 2,230 & $2{,}224\,{\pm}\,7$ & 70.8 & 24.7 & 0.1 & 30.7 \\
FlashStates + Gateway Budgeter & 1,163 & 1,165 & 1,127 & $1{,}152\,{\pm}\,22$ & 93.2 & 2.4 & 0.0 & 7.2 \\
FlashStates + CONCUR & 1,012 & 989 & 973 & $991\,{\pm}\,20$ & 95.5 & 0.1 & 0.0 & 4.7 \\
FlashStates + \sys{} admission & 1,237 & 1,200 & 1,214 & $1{,}217\,{\pm}\,18$ & 94.9 & 0.6 & 0.1 & 5.3 \\
\sys{} (tuned static window) & 942 & 945 & 938 & $\mathbf{942\,{\pm}\,4}$ & 95.2 & 0.3 & 0.1 & 5.1 \\
\textbf{\sys{}} & 1,012 & 1,010 & 990 & $1{,}004\,{\pm}\,12$ & 95.6 & 0.0 & 0.0 & 4.7 \\
\bottomrule
\end{tabular*}
\end{table}

\subsection{Admission, Page Protection, and Checkpoint Management}
\label{app:mech}

\paragraph{Admission with and without trimming.}
On OpenHands with tool waits, switching FlashStates from $C{=}36$ ($4{,}698\,\mathrm{s}$; Table~\ref{tab:app_closed}) to \sys{} admission cuts makespan by $23.4\%$ ($3{,}601\,\mathrm{s}$), and upgrading to \sys{}'s backend reaches $2{,}983\,\mathrm{s}$ (Table~\ref{tab:crossed_sb}). On SWE-agent, tightening admission without trimming charges the ledger for edited suffixes, slowing \sys{}'s backend from $4{,}158$ to $4{,}459\,\mathrm{s}$ (and leaving FlashStates at $4{,}649\,\mathrm{s}$); enabling selective trimming reverses this trend, accelerating \sys{} monotonically across dynamic admission layers to $3{,}783\,\mathrm{s}$ (and reducing FlashStates + \sys{} admission to $4{,}228\,\mathrm{s}$; Table~\ref{tab:app_closed}).

\begin{table}[!ht]
\caption{Mean makespan (s) across cache backends and matched dynamic admission policies (static $C{=}36$ and tuned-window controls appear in Tables~\ref{tab:main} and~\ref{tab:app_closed}). Bold marks the shortest time per workload.}
\label{tab:crossed_sb}
\centering
\small
\setlength{\tabcolsep}{4pt}
\renewcommand{\arraystretch}{1.06}
\begin{tabular*}{\linewidth}{@{\extracolsep{\fill}}llrrr@{}}
\toprule
Workload & Cache & Execution budget only & Persistent ledger & \sys{} admission \\
\midrule
OpenHands, waits & FlashStates & 4,619 & 3,938 & 3,601 \\
& \textbf{\sys{}} & 4,079 & 3,498 & \textbf{2,983} \\
\addlinespace[3pt]
SWE-agent, waits & FlashStates (without trimming) & 4,899 & 4,649 & 4,649 \\
& \sys{} without trimming & 4,158 & 4,468 & 4,459 \\
& \textbf{\sys{}} & 3,921 & 3,794 & \textbf{3,783} \\
\addlinespace[3pt]
Mix, waits & FlashStates & 7,084 & 6,354 & \textbf{5,245} \\
& \textbf{\sys{}} & 5,385 & 5,325 & 5,284 \\
\addlinespace[3pt]
OpenHands, no waits & FlashStates & 1,221 & 1,220 & 1,217 \\
& \textbf{\sys{}} & \textbf{963} & 974 & 1,004 \\
\bottomrule
\end{tabular*}
\end{table}

\paragraph{Protecting waiting sessions and accounting for recurrent pages.}
Holding the persistent ledger and warm-first priority fixed on OpenHands with tool waits (Table~\ref{tab:mech_iso}, Panel~A), applying soft page protection symmetrically to warm turns gains $0.7\text{ pp}$ in hit rate ($85.6\%$ vs.\ $84.9\%$) at the cost of $2.8\times$ more deferred turns ($1{,}169$ vs.\ $425$), higher follow-up p95/p99 TTFT ($3.67 / 110.1\,\mathrm{s}$ vs.\ $2.89 / 71.5\,\mathrm{s}$), and $2.7\%$ longer makespan. Conversely, Page-Aware ThunderAgent charges for recurrent checkpoint pages while still discounting waiting sessions, leaving its hit rate and makespan ($52.2\%$, $3{,}665\,\mathrm{s}$) nearly identical to token-only ThunderAgent ($52.1\%$, $3{,}648\,\mathrm{s}$).

\begin{table}[!ht]
\caption{Page-protection and checkpoint-export isolations on Qwen3.5-4B with tool waits. Panel~A counts each deferred turn once; Panel~B keeps fork capture and selective trimming enabled. Bold marks the lowest latency and shortest makespan in each panel.}
\label{tab:mech_iso}
\centering
\small
\setlength{\tabcolsep}{2.5pt}
\renewcommand{\arraystretch}{1.06}
\begin{tabular*}{\linewidth}{@{\extracolsep{\fill}}lrrrrrrrr@{}}
\toprule
\multicolumn{6}{@{}l}{\emph{A. OpenHands: page protection and waiting-session accounting}} & \multicolumn{2}{c}{Follow-up TTFT (s)} & \\
\cmidrule(lr){7-8}
Variant & $H_{\mathrm{hyb}}$ (\%) & $G_{\mathrm{KV}}$ (pp) & $G_{\mathrm{ckpt}}$ (pp) & Prefill (M) & Deferred turns & p95 & p99 & Makespan (s) \\
\midrule
Page-Aware ThunderAgent & 52.2 & 43.4 & 0.0 & 55.78 & 0 & 347.12 & 985.45 & 3,665 \\
Symmetric shield & 85.6 & 10.0 & 0.1 & 16.84 & 1,169 & 3.67 & 110.07 & 3,063 \\
\textbf{\sys{} (Asymmetric shield)} & 84.9 & 10.6 & 0.2 & 17.64 & 425 & \textbf{2.89} & \textbf{71.48} & \textbf{2,983} \\
\bottomrule
\end{tabular*}
\par\smallskip
\begin{tabular*}{\linewidth}{@{\extracolsep{\fill}}llrrrrrr@{}}
\multicolumn{8}{@{}l}{\emph{B. SWE-agent: checkpoint export and adaptive gating}}\\
Export & Adaptive gating & Chunk splits & $H_{\mathrm{hyb}}$ (\%) & $G_{\mathrm{KV}}$ (pp) & $G_{\mathrm{ckpt}}$ (pp) & Prefill (M) & Makespan (s) \\
\midrule
Chunked & Off & 9,606 & 51.2 & 12.9 & 0.5 & 43.35 & 3,968 \\
Chunked & On & 3,067 & 53.1 & 11.3 & 0.2 & 41.65 & 3,797 \\
Fused & Off & 0 & 52.5 & 11.6 & 0.5 & 42.19 & 3,800 \\
\textbf{Fused (\sys{})} & \textbf{On} & 0 & 54.2 & 10.1 & 0.4 & 40.75 & \textbf{3,783} \\
\bottomrule
\end{tabular*}
\end{table}

\paragraph{Exporting checkpoints.}
Adaptive gating reduces the number of fused exports from $31{,}000$ to $16{,}100$ per batch. Its effect on makespan is larger with chunked export, where an interior checkpoint can split a prefill chunk: gating avoids $6{,}539$ splits and saves $171\,\mathrm{s}$ with chunked export, compared with $17\,\mathrm{s}$ with fused export (Table~\ref{tab:mech_iso}, Panel~B).

\subsection{Checkpoint Size, Tool Waits, and Admission Limits}
\label{app:sweeps}

At a quarter of the original tool wait ($\gamma{=}0.25$), increasing checkpoint size from three to nine pages raises ThunderAgent's refault rate from $33.3\%$ to $85.2\%$, while \sys{} stays below $12\%$ (Table~\ref{tab:surface_iso}, Panel~A; under full tool waits, ThunderAgent sustains a $95.1\%$ hit rate on attention-only Qwen3-4B with $g{=}0$ across Seeds~90--92 versus $52.1\%$ on hybrid Qwen3.5-4B with $g{=}3$). Across all $14$ settings, the pressure $\rho_{\mathrm{TA}}$ derived in Appendix~\ref{app:proofs} has rank correlation $0.92$ with both ThunderAgent's refault rate and its makespan.

\begin{table}[!ht]
\caption{Controlled single-seed sweeps on OpenHands and Mix (Seed~96, except OpenHands without waits in Panel~B on development Seed~75). Panel~A scales OpenHands tool waits by $\gamma$ and varies pages per checkpoint $g_{\mathrm{eff}}$. Panel~B compares each regime's best tested fixed limit $C$ against \sys{} ($\theta_d{=}0.85$) on the same seed. Panel~C sweeps admission-only FlashStates + Refault-AIMD hyperparameters on OpenHands with tool waits.}
\label{tab:surface_iso}
\centering
\small
\setlength{\tabcolsep}{2pt}
\renewcommand{\arraystretch}{1.04}
\begin{tabular*}{\linewidth}{@{\extracolsep{\fill}}rrrrrrrrr@{}}
\toprule
\multicolumn{3}{@{}l}{\emph{A. OpenHands 2D $(g_{\mathrm{eff}}, \gamma)$ surface}} & \multicolumn{3}{c}{ThunderAgent} & \multicolumn{3}{c@{}}{\sys{}}\\
\cmidrule(lr){4-6}\cmidrule(l){7-9}
$\gamma$ & $g_{\mathrm{eff}}$ & $\rho_{\mathrm{TA}}$ & Refault (\%) & Tokens/turn & Time (s) & Refault (\%) & Tokens/turn & Time (s) \\
\midrule
0.00 & 3 & 1.08 & 4.5 & 501 & 1,095 & 0.0 & 4 & 1,050 \\
0.05 & 3 & 1.17 & 11.8 & 1,559 & 1,389 & 3.1 & 445 & 1,139 \\
0.10 & 3 & 1.30 & 18.8 & 2,461 & 1,649 & 5.6 & 790 & 1,295 \\
0.15 & 3 & 1.43 & 25.0 & 3,343 & 1,925 & 8.3 & 1,135 & 1,399 \\
\addlinespace[2pt]
0.25 & 3 & 1.70 & 33.3 & 4,429 & 2,205 & 11.4 & 1,523 & 1,553 \\
0.25 & 6 & 1.83 & 57.3 & 7,427 & 3,090 & 11.1 & 1,491 & 1,610 \\
0.25 & 9 & 1.96 & 85.2 & 10,795 & 4,179 & 11.7 & 1,568 & 1,663 \\
\addlinespace[2pt]
0.50 & 3 & 2.40 & 48.2 & 6,515 & 2,888 & 13.9 & 1,819 & 2,088 \\
0.50 & 6 & 2.58 & 70.8 & 9,255 & 3,694 & 17.3 & 2,209 & 2,099 \\
0.50 & 9 & 2.76 & 87.6 & 11,231 & 4,315 & 13.9 & 1,865 & 2,080 \\
\addlinespace[2pt]
1.00 & 3 & 3.83 & 62.8 & 8,665 & 3,648 & 16.0 & 2,005 & 2,824 \\
1.00 & 6 & 4.11 & 81.5 & 10,721 & 4,141 & 19.2 & 2,503 & 2,965 \\
1.00 & 9 & 4.40 & 88.3 & 11,391 & 4,419 & 16.6 & 2,145 & 2,852 \\
1.00 & 12 & 4.69 & 95.1 & 12,225 & 4,746 & 16.6 & 2,107 & 3,087 \\
\bottomrule
\end{tabular*}
\par\smallskip\raggedright\footnotesize
For each returning turn, we measure how many tokens of the previous prompt must be recomputed at first admission, rounding the previous length down to the $16$-token hash grid. Refault reports the share losing at least one KV page ($528$ tokens), and Tokens/turn reports mean lost shared tokens per turn.
\par\medskip\centering\small
\begin{tabular*}{\linewidth}{@{\extracolsep{\fill}}llrrrr@{}}
\multicolumn{6}{@{}l}{\emph{B. Fixed session limits}} \\
Workload & Cache policy & Limits tested & Best $C$ & Best time (s) & \sys{} (s) \\
\midrule
OpenHands, waits & FlashStates & 4, 8, 12, 16, 24, 36, 48, 64 & 8 & 3,020 & \textbf{2,824} \\
OpenHands, waits & TTL pinning & 4, 8, 12, 16, 24, 36, 48, 64 & 8 & 3,017 & \textbf{2,824} \\
Mix, waits & FlashStates & 16, 24, 36 & 16 & 5,647 & \textbf{5,502} \\
OpenHands, no waits & TTL pinning & 16, 24, 36, 48, 64 & 24 & 1,082 & \textbf{1,019} \\
\bottomrule
\end{tabular*}
\par\medskip
\begin{tabular*}{\linewidth}{@{\extracolsep{\fill}}rrrrrrr@{}}
\multicolumn{7}{@{}l}{\emph{C. FlashStates + Refault-AIMD on OpenHands with tool waits}}\\
Update (s) & Threshold (\%) & Increase & Multiplier & Min.\ window & Median window & Time (s) \\
\midrule
5 & 10 & 2 & 0.75 & 4 & 6.0 & 8,788 \\
20 & 10 & 2 & 0.75 & 4 & 4.5 & 13,824 \\
20 & 10 & 2 & 0.90 & 4 & 6.8 & 13,224 \\
20 & 20 & 2 & 0.85 & 4 & 8.0 & 9,817 \\
30 & 20 & 4 & 0.90 & 4 & 12.0 & 8,354 \\
30 & 25 & 2 & 0.90 & 16 & 18.2 & 7,184 \\
\bottomrule
\end{tabular*}
\end{table}

\paragraph{Fixed limits, reactive feedback, and checkpoint density.}
The best tested fixed limit on OpenHands shifts from $C{=}8$ sessions with tool waits to $C{=}24$ without waits, and to $C{=}16$ on Mix, trailing \sys{} on every tested setting (Table~\ref{tab:surface_iso}, Panel~B). Under tool waits, Refault-AIMD repeatedly expands and contracts its admission window: its fastest OpenHands setting takes $7{,}184\,\mathrm{s}$ (vs.\ $3{,}020\,\mathrm{s}$ for FlashStates at $C{=}8$ and $2{,}824\,\mathrm{s}$ for \sys{}), while its $5\,\mathrm{s}$ update setting takes $11{,}686\,\mathrm{s}$ on Mix and completes $193$ of $200$ SWE-agent sessions within the $4\,\mathrm{h}$ cutoff. Finally, denser uniform checkpoints shorten fallback distance while consuming more pages per session (Proposition~\ref{prop:model}); under execution-budget-only admission on OpenHands with waits, dense checkpointing finishes in $3{,}880\,\mathrm{s}$ versus $3{,}813\,\mathrm{s}$ with a single tail checkpoint (Seed~96). Varying \sys{}'s secondary thresholds on OpenHands with tool waits---transit floor $\tau_s \in \{0.5, 2.0, 5.0\}\,\mathrm{s}$, warm-turn hit threshold $\theta_{\mathrm{warm}} \in \{0.25, 0.50, 0.75\}$, or return-gap quantile ($0.60\text{--}0.90$)---shifts makespan by at most $7.1\%$, outperforming every default external baseline across all settings.

\section{Online Serving under Varying Load}
\label{app:openloop}

\subsection{Steady Arrival Rates}

On Qwen3.5-4B at $0.120$ sessions/s, \sys{} raises standard SLO attainment from $54.8\%$ to $82.4\%$ over FlashStates under the same admission policy (Table~\ref{tab:app_open}). Almost the entire gain comes at the first turn: of $660$ OpenHands sessions, $546$ receive their first token within $120\,\mathrm{s}$ under \sys{}, compared with $362$ under FlashStates (the corresponding counts meeting the full SLO are $544$ and $362$). Single-rate overload probes of admission-only FlashStates + Refault-AIMD on Seed~96 similarly attain only $19.1\%$ on Nemotron-H at $0.105$ sessions/s ($53$ unfinished sessions) and $23.6\%$ on Qwen3.5-4B at $0.120$ sessions/s ($78$ unfinished sessions).

\begin{table}[!ht]
\caption{Online goodput and latency on OpenHands across Seeds 96--98. The left columns summarize each arrival-rate sweep; the right columns report standard SLO attainment and mean per-seed p95 TTFT at the indicated critical rate $r$. Capacity, peak goodput, and $r$ are in sessions/s. Bold marks the best value per column in each group.}
\label{tab:app_open}
\centering
\small
\setlength{\tabcolsep}{2pt}
\renewcommand{\arraystretch}{1.08}
\begin{tabular*}{\linewidth}{@{\extracolsep{\fill}}lrrrrrrrr@{}}
\toprule
& \multicolumn{3}{c}{SLO capacity by seed} & Mean peak & \multicolumn{2}{c}{At rate $r$} & \multicolumn{2}{c@{}}{p95 TTFT (s)}\\
\cmidrule(lr){2-4}\cmidrule(lr){6-7}\cmidrule(l){8-9}
System & 96 & 97 & 98 & goodput & $r$ & SLO (\%) & First & Follow-up \\
\midrule
\multicolumn{9}{@{}l}{\emph{Nemotron-H 9B with tool waits}} \\
TTL pinning ($C{=}36$) & 0.085 & 0.095 & $<0.085$ & 0.0717 & 0.105 & 46.1 & 1,229.3 & 13.14 \\
ThunderAgent & $<0.085$ & 0.085 & $<0.085$ & 0.0508 & 0.105 & 31.8 & 2,176.1 & 26.19 \\
FlashStates ($C{=}36$) & $<0.085$ & 0.095 & $<0.085$ & 0.0549 & 0.105 & 37.6 & 1,800.2 & 18.82 \\
FlashStates + CONCUR & $<0.085$ & $<0.085$ & $<0.085$ & 0.0317 & 0.105 & 27.1 & 1,162.0 & 22.07 \\
FlashStates + \sys{} admission & 0.095 & 0.095 & 0.085 & 0.0861 & 0.105 & 65.6 & 286.6 & 3.19 \\
\textbf{\sys{}} & \textbf{0.105} & \textbf{0.105} & \textbf{0.095} & \textbf{0.0983} & 0.105 & \textbf{89.1} & \textbf{130.7} & \textbf{2.35} \\
\midrule
\multicolumn{9}{@{}l}{\emph{Qwen3.5-4B with tool waits}} \\
TTL pinning ($C{=}36$) & 0.105 & 0.120 & 0.095 & 0.1034 & 0.120 & 62.9 & 384.3 & 9.99 \\
ThunderAgent & 0.105 & 0.120 & 0.095 & 0.1034 & 0.120 & 47.0 & \textbf{134.8} & 30.34 \\
CONCUR & 0.105 & 0.105 & 0.095 & 0.1015 & 0.120 & 58.2 & 432.5 & 13.73 \\
FlashStates ($C{=}36$) & 0.095 & 0.105 & $<0.095$ & 0.0869 & 0.120 & 55.0 & 696.6 & 10.88 \\
FlashStates + CONCUR & $<0.095$ & $<0.095$ & $<0.095$ & 0.0570 & 0.120 & 40.3 & 1,073.8 & 17.96 \\
FlashStates + \sys{} admission & 0.095 & 0.095 & $<0.095$ & 0.0812 & 0.120 & 54.8 & 493.2 & 1.57 \\
\textbf{\sys{}} & \textbf{0.120} & \textbf{0.120} & \textbf{0.095} & \textbf{0.1061} & 0.120 & \textbf{82.4} & 167.9 & \textbf{1.25} \\
\midrule
\multicolumn{9}{@{}l}{\emph{Qwen3.5-27B (TP2) without tool waits}} \\
TTL pinning ($C{=}36$) & 0.100 & 0.100 & 0.090 & 0.0963 & 0.130 & 38.0 & 401.8 & 0.98 \\
\sys{} (tuned static window) & 0.130 & 0.130 & 0.110 & 0.1205 & 0.140 & 53.6 & 225.4 & \textbf{0.83} \\
\textbf{\sys{}} & \textbf{0.140} & \textbf{0.140} & \textbf{0.120} & \textbf{0.1250} & 0.140 & \textbf{79.9} & \textbf{152.0} & 0.91 \\
\midrule
\multicolumn{9}{@{}l}{\emph{Nemotron-H 9B without tool waits}} \\
TTL pinning ($C{=}36$) & 0.160 & 0.160 & 0.140 & 0.1533 & 0.200 & 43.2 & 272.1 & 0.67 \\
CONCUR & 0.160 & 0.160 & 0.140 & 0.1533 & 0.200 & 41.5 & 290.8 & 0.65 \\
FlashStates ($C{=}36$) & 0.220 & 0.220 & 0.200 & 0.2121 & 0.220 & 84.1 & 123.2 & 0.50 \\
\sys{} (tuned static window) & 0.220 & 0.220 & 0.200 & 0.2118 & 0.220 & 84.5 & 123.2 & \textbf{0.49} \\
\textbf{\sys{}} & \textbf{0.220} & \textbf{0.240} & \textbf{0.220} & \textbf{0.2142} & 0.220 & \textbf{97.1} & \textbf{89.0} & 0.53 \\
\bottomrule
\end{tabular*}
\par\smallskip\raggedright\footnotesize
Capacity is the highest tested rate achieving $\ge 90\%$ standard SLO attainment at that rate and all lower tested rates (e.g., $<0.085$ indicates attainment fell below $90\%$ at the lowest tested rate of $0.085$ sessions/s). Peak goodput and p95 TTFT are computed per seed before averaging. On Nemotron-H with tool waits, FlashStates + \sys{} admission uses one checkpoint per chain.
\end{table}

\paragraph{Session duration and cohort breakdown.}
At $0.120$ sessions/s on Qwen3.5-4B, where all systems complete all $660$ arriving sessions across Seeds~96--98, \sys{} finishes sessions in a mean arrival-to-completion duration (including admission delays and tool waits) of $717\,\mathrm{s}$, compared with $890\,\mathrm{s}$ under FlashStates + \sys{} admission and $1{,}084\text{--}1{,}615\,\mathrm{s}$ across external baselines; excluding external tool waits, total server queueing and execution time per session averages $135.2\,\mathrm{s}$ under \sys{} versus $308.2\,\mathrm{s}$ for FlashStates + \sys{} admission ($2.3\times$) and $501.6\text{--}1{,}033.2\,\mathrm{s}$ across external baselines ($3.7\text{--}7.6\times$). On Nemotron-H 9B at $0.105$ sessions/s, switching from FlashStates + \sys{} admission to \sys{} similarly cuts mean arrival-to-completion duration across the $660$ completed sessions from $919$ to $792\,\mathrm{s}$ (and server time from $341.5$ to $214.9\,\mathrm{s}$, $1.6\times$). Grouping closed-loop OpenHands sessions into shorter and longer halves by turn count shows consistent reductions across both cohorts ($587 / 680\,\mathrm{s}$ under \sys{} vs.\ $882 / 1{,}055\,\mathrm{s}$ for FlashStates + \sys{} admission and $1{,}528\text{--}2{,}391 / 1{,}967\text{--}2{,}530\,\mathrm{s}$ across external baselines; $615 / 944\,\mathrm{s}$ vs.\ $743\text{--}1{,}162 / 1{,}144\text{--}1{,}846\,\mathrm{s}$ on SWE-agent).

\paragraph{Stricter latency targets.}
Under the strict SLO in \S\ref{sec:setup} ($T_1 \le 60\,\mathrm{s}$ and follow-up $\le 5\,\mathrm{s}$), \sys{} widens its mean peak goodput advantage over FlashStates + \sys{} admission to $19.3\%$ on Nemotron-H 9B ($0.0897$ vs.\ $0.0752\,\mathrm{sess/s}$; $+36\text{--}269\%$ over external baselines at $0.0243\text{--}0.0658\,\mathrm{sess/s}$) and $32.3\%$ on Qwen3.5-4B ($0.0946$ vs.\ $0.0715\,\mathrm{sess/s}$).

\subsection{Traffic Bursts}
\label{app:bursts}

On Qwen3.5-4B running OpenHands with tool waits, the arrival rate rises from $0.095$ to $0.240$ sessions/s during $[400, 750)\,\mathrm{s}$ and returns to $0.095$ thereafter. While new arrivals continue to drain through the admission queue after the burst subsides, \sys{} holds follow-up p95 TTFT at $1.35\,\mathrm{s}$ for sessions arriving during the burst and $1.25\,\mathrm{s}$ for sessions arriving afterward (Table~\ref{tab:app_burst}). With the same admission policy, both FlashStates and \sys{} complete all $284$ post-burst sessions, while \sys{}'s backend cuts post-burst first-turn p95 from $598.9$ to $353.8\,\mathrm{s}$ and lifts standard SLO attainment from $4.1\%$ to $38.3\%$.

\begin{table}[!ht]
\caption{Session outcomes by arrival phase across the 3-phase traffic burst on Qwen3.5-4B OpenHands with tool waits: before ($[0,400)\,\mathrm{s}$), during ($[400,750)\,\mathrm{s}$), and after ($[750,1{,}750)\,\mathrm{s}$) the burst.}
\label{tab:app_burst}
\centering
\small
\setlength{\tabcolsep}{3pt}
\renewcommand{\arraystretch}{1.08}
\begin{tabular*}{\linewidth}{@{\extracolsep{\fill}}lrrrrrrr@{}}
\toprule
& \multicolumn{3}{c}{Standard SLO (\%)} & \multicolumn{2}{c}{First-turn p95 (s)} & \multicolumn{2}{c@{}}{Follow-up p95 (s)} \\
\cmidrule(lr){2-4}\cmidrule(lr){5-6}\cmidrule(l){7-8}
System & Before & During & After & During & After & During & After \\
\midrule
TTL pinning ($C{=}36$) & \textbf{100.0} & 67.1 & 4.8 & \textbf{0.7} & 807.7 & 9.71 & 15.78 \\
ThunderAgent & 64.4 & 16.9 & 0.4 & 5.4 & \textbf{221.5} & 113.90 & 53.67 \\
FlashStates + \sys{} admission & \textbf{100.0} & 82.3 & 4.1 & 346.1 & 598.9 & 2.37 & 2.97 \\
\textbf{\sys{}} & \textbf{100.0} & \textbf{86.4} & \textbf{38.3} & 246.7 & 353.8 & \textbf{1.35} & \textbf{1.25} \\
\bottomrule
\end{tabular*}
\end{table}

\begin{figure}[!ht]
\centering
\includegraphics[width=\linewidth]{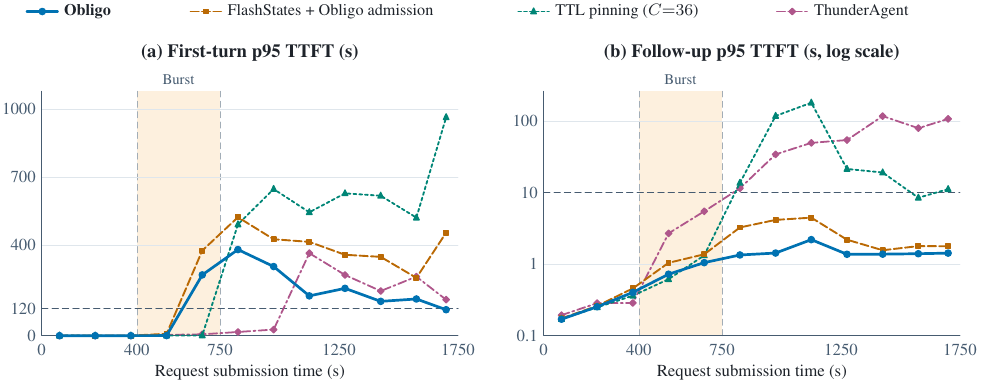}
\caption{\textbf{\sys{} keeps follow-up latency low as the first-turn queue drains.} Individual requests are grouped by submission time in $150\,\mathrm{s}$ bins ($100\,\mathrm{s}$ in the final bin), averaging per-seed p95s across three seeds. Under \sys{}, first-turn p95 peaks at $381\,\mathrm{s}$ after the burst and drains to $115\,\mathrm{s}$ in the final bin (vs.\ $455\,\mathrm{s}$ for FlashStates + \sys{} admission), while follow-up p95 remains below $2.3\,\mathrm{s}$ in every bin.}
\label{fig:burst}
\end{figure}

\subsection{Workload Shifts}
\label{app:shifts}

\begin{figure}[!ht]
\centering
\includegraphics[width=\linewidth]{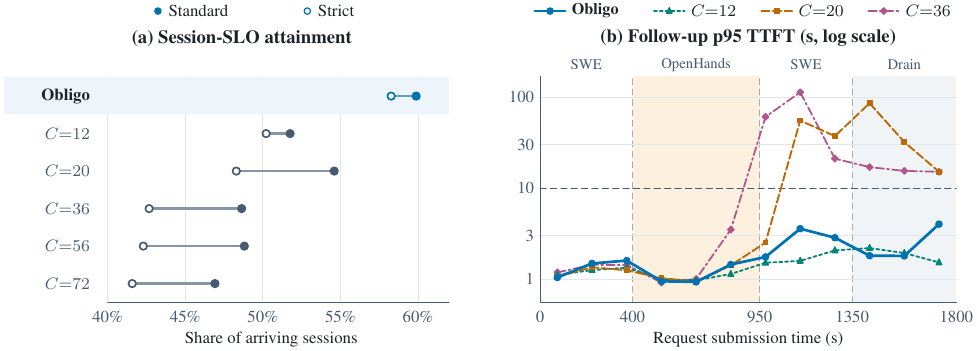}
\caption{\textbf{The best fixed concurrency limit changes with the latency target.} \textbf{(a)} Standard and strict Session-SLO attainment across fixed session limits $C$ and \sys{} on the same backend. \textbf{(b)} Time-binned follow-up p95 TTFT ($150\,\mathrm{s}$ bins, log scale) across the SWE-agent $\to$ OpenHands $\to$ SWE-agent shift and drain.}
\label{fig:nonstationary}
\end{figure}

A single uninterrupted Qwen3.5-4B server handles three successive streams with tool waits: SWE-agent at $0.20$ sessions/s for $400\,\mathrm{s}$, OpenHands at $0.16$ sessions/s for $550\,\mathrm{s}$, and SWE-agent at $0.18$ sessions/s for $400\,\mathrm{s}$, keeping all cache and admission parameters unchanged across transitions (Table~\ref{tab:app_ns}). On the \sys{} backend, a $12$-session limit keeps follow-up p95 at $1.45\,\mathrm{s}$, whereas raising the limit to $20$ lifts OpenHands Phase-2 attainment from $54.5\%$ to $62.0\%$ at the cost of more than doubling follow-up p95 ($3.10\,\mathrm{s}$) and spiking above $50\,\mathrm{s}$ after Phase~2 (Figure~\ref{fig:nonstationary}b). The best fixed limit therefore shifts with the latency target, while \sys{} achieves the highest mean attainment under both standard ($+5.3\text{ pp}$ over $C{=}20$, leading on every seed) and strict ($+8.1\text{ pp}$ over $C{=}12$) SLOs.

\begin{table}[!ht]
\caption{Single-server 3-phase workload-shift evaluation across Seeds 96--98 ($221$, $294$, and $229$ arriving sessions). Overall SLO attainment and completion cover all arrivals; Phase~2 reports standard SLO attainment among OpenHands arrivals; Phase~3 counts sessions completed by the end of the drain out of $227$ Phase-3 arrivals pooled across the three seeds.}
\label{tab:app_ns}
\centering
\footnotesize
\setlength{\tabcolsep}{2pt}
\renewcommand{\arraystretch}{1.08}
\begin{tabular*}{\linewidth}{@{\extracolsep{\fill}}lrrrrrrrrr@{}}
\toprule
& \multicolumn{4}{c}{Standard SLO (\%)} & Strict & Overall & Phase 2 & Phase 3 & Follow-up\\
\cmidrule(lr){2-5}
System & 96 & 97 & 98 & Mean & SLO (\%) & Done (\%) & SLO (\%) & Done & p95 (s)\\
\midrule
TTL pinning ($C{=}36$) & 54.8 & 40.1 & 49.3 & 48.1 & 41.6 & 79.5 & 49.3 & 92 & 7.66 \\
ThunderAgent & 35.3 & 25.9 & 30.6 & 30.6 & 16.4 & 67.5 & 13.5 & 110 & 47.66 \\
CONCUR & 48.9 & 29.9 & 37.6 & 38.8 & 37.0 & 90.7 & 35.7 & 157 & 12.63 \\
FlashStates ($C{=}24$) & 52.9 & 39.1 & 49.8 & 47.3 & 41.2 & 81.4 & 46.2 & 99 & 6.45 \\
FlashStates ($C{=}36$) & 52.9 & 39.5 & 48.9 & 47.1 & 40.3 & 77.9 & 47.4 & 85 & 7.97 \\
FlashStates ($C{=}64$) & 53.4 & 36.7 & 45.0 & 45.0 & 39.7 & 74.4 & 44.7 & 73 & 10.88 \\
\midrule
FlashStates + \sys{} admission & 60.2 & 47.3 & 53.7 & 53.7 & 51.3 & 89.3 & 60.2 & 145 & 2.04 \\
\sys{} ($C{=}12$) & 57.9 & 40.1 & 57.2 & 51.8 & 50.2 & 95.1 & 54.5 & 189 & \textbf{1.45} \\
\sys{} ($C{=}20$) & 57.5 & 50.0 & 56.3 & 54.6 & 48.3 & 91.0 & 62.0 & 160 & 3.10 \\
\sys{} ($C{=}36$) & 55.2 & 40.5 & 50.2 & 48.6 & 42.7 & 80.0 & 50.4 & 95 & 7.13 \\
\sys{} ($C{=}56$) & 54.8 & 40.1 & 51.5 & 48.8 & 42.3 & 76.9 & 52.0 & 83 & 8.93 \\
\sys{} ($C{=}72$) & 53.4 & 38.4 & 48.9 & 46.9 & 41.6 & 76.7 & 47.2 & 82 & 10.99 \\
\textbf{\sys{}} & \textbf{67.9} & \textbf{52.4} & \textbf{59.4} & \textbf{59.9} & \textbf{58.3} & \textbf{95.9} & \textbf{76.1} & \textbf{195} & 1.67 \\
\bottomrule
\end{tabular*}
\end{table}

\clearpage
\section{Live Agent Tasks on \texorpdfstring{$\tau^2$}{tau2}-Bench}
\label{app:live}

On $\tau^2$-Bench \citep{barres2025tau2}, generated responses drive subsequent tool calls. We run Qwen3.5-9B on three seed pairs (316--317, 318--319, 320--321). For agent and user-simulator calls, we average wall time and throughput over runs and pool calls for p95 latency. Grading requests share the server and bypass session admission.

\subsection{Standard Airline and Retail Tasks}

On Retail, \sys{} lowers p95 call latency by $22.3\text{--}35.0\%$ relative to the five external baselines ($80.3$ to $62.4\,\mathrm{s}$ against TTL pinning at $C{=}36$, the highest-throughput system). On Airline, it achieves the lowest p95 latency ($45.3\,\mathrm{s}$) alongside the highest observed mean reward ($0.737$). Pooled across both domains, \sys{} meets the reward non-inferiority criterion against all seven comparators (Table~\ref{tab:live_tau2}).

\begin{table}[!ht]
\caption{\textbf{\sys{} has the lowest p95 call latency on both domains.} Both tables report prompt throughput in thousands of tokens/s, p95 in seconds, and reward differences (\sys{} minus comparator) with paired 95\% bootstrap intervals.}
\label{tab:live_tau2}
\centering
\small
\setlength{\tabcolsep}{2pt}
\renewcommand{\arraystretch}{1.05}
\begin{tabular*}{\linewidth}{@{\extracolsep{\fill}}lrrrrrrc@{}}
\toprule
& \multicolumn{3}{c}{Airline (300 task runs)} & \multicolumn{3}{c}{Retail (684 task runs)} & Pooled reward \\
\cmidrule(lr){2-4}\cmidrule(lr){5-7}\cmidrule(l){8-8}
System & Throughput & p95 & Reward & Throughput & p95 & Reward & $\Delta$ [95\% CI] \\
\midrule
TTL pinning ($C{=}36$) & 19.9 & 47.9 & 0.717 & \textbf{31.5} & 80.3 & 0.595 & $+0.011\;[-.022,+.043]$ \\
TTL pinning (uncapped) & 19.4 & 53.7 & 0.730 & 21.3 & 96.1 & 0.607 & $-0.001\;[-.030,+.028]$ \\
ThunderAgent & 19.2 & 53.3 & 0.703 & 22.4 & 94.8 & 0.614 & $+0.002\;[-.027,+.034]$ \\
CONCUR & 19.4 & 76.3 & 0.710 & 23.7 & 81.4 & 0.640 & $-0.018\;[-.049,+.011]$ \\
FlashStates ($C{=}36$) & 22.0 & 57.0 & 0.710 & 24.3 & 85.5 & 0.617 & $-0.002\;[-.034,+.028]$ \\
\midrule
FlashStates + \sys{} admission & 20.2 & 46.1 & 0.713 & 28.7 & 67.3 & 0.589 & $+0.016\;[-.016,+.048]$ \\
\sys{} (tuned static window) & \textbf{22.7} & 51.0 & 0.723 & 29.7 & 82.6 & 0.626 & $-0.012\;[-.043,+.018]$ \\
\textbf{\sys{}} & 22.0 & \textbf{45.3} & 0.737 & 28.0 & \textbf{62.4} & 0.602 & ref. \\
\bottomrule
\end{tabular*}
\par\smallskip
\parbox{\linewidth}{\footnotesize Both TTL policies pin for $2\,\mathrm{s}$. Reward differences are paired by domain, task, and seed across $984$ runs ($983$ for CONCUR) and pooled across domains; all $95\%$ bootstrap confidence intervals have lower bounds above the non-inferiority margin of $-0.05$.}
\end{table}

On Airline, \sys{} handles $16.43$ million prompt tokens per run versus $13.78$ million for the tuned static window at similar throughput. Wall time varies least under \sys{} (standard deviation $17\,\mathrm{s}$ vs.\ $91\text{--}335\,\mathrm{s}$ across the other systems).

\subsection{Retail with Rolling Observation Masking}

With SWE-agent-style masking, we hide all but the two latest tool outputs in the agent's prompt. When the third arrives, a placeholder replaces the first and invalidates the previous tail checkpoint. A checkpoint just before the edit still matches. Masking affects $49\text{--}51\%$ of interaction calls across systems. We leave the simulator and grader unchanged.

\begin{table}[!ht]
\caption{\textbf{Fork capture cuts coupled recovery loss by 60\% and wall time by 15\% relative to \sys{} without fork capture.} Each system completes 684 task runs. We count cache hits once per server request at first admission.}
\label{tab:live_masked}
\centering
\small
\setlength{\tabcolsep}{1.4pt}
\renewcommand{\arraystretch}{1.05}
\begin{tabular*}{\linewidth}{@{\extracolsep{\fill}}lrrrrrrrrrc@{}}
\toprule
& \multicolumn{5}{c}{Prefix reuse and work per run} & \multicolumn{3}{c}{Serving} & \multicolumn{2}{c@{}}{Task reward} \\
\cmidrule(lr){2-6}\cmidrule(lr){7-9}\cmidrule(l){10-11}
System & $H_{\mathrm{KV}}$ & $G_{\mathrm{ckpt}}$ & $H_{\mathrm{hyb}}$ & Prefill & Trims & Time & Throughput & p95 & Mean & $\Delta$ [95\% CI] \\
\midrule
TTL pinning ($C{=}36$) & 78.84 & 2.74 & 76.11 & 7.76 & 0 & $1{,}275\pm77$ & 25.2 & 76.6 & 0.526 & $-0.001\;[-.040,+.038]$ \\
ThunderAgent & 69.75 & 1.23 & 68.52 & 10.52 & 0 & $1{,}548\pm261$ & 21.5 & 79.5 & 0.523 & $+0.001\;[-.038,+.041]$ \\
FlashStates ($C{=}36$) & 77.28 & 3.21 & 74.07 & 8.32 & 0 & $1{,}207\pm54$ & 26.2 & 88.6 & 0.528 & $-0.003\;[-.042,+.038]$ \\
\midrule
\sys{} without fork capture & 79.68 & 8.22 & 71.46 & 9.96 & 97 & $1{,}412\pm147$ & 24.4 & 71.6 & 0.531 & $-0.006\;[-.042,+.032]$ \\
\textbf{\sys{}} & 80.30 & 3.25 & 77.05 & 7.68 & 967 & $\mathbf{1{,}201}\pm169$ & \textbf{27.7} & \textbf{68.6} & 0.525 & ref. \\
\bottomrule
\end{tabular*}
\par\smallskip
\parbox{\linewidth}{\footnotesize Hit rates are percentages, $G_{\mathrm{ckpt}}$ is in percentage points, prefill in millions of uncached tokens, and time in seconds (mean $\pm$ SD).}
\end{table}

Fork capture raises KV coverage by $0.62$ percentage points and realized reuse by $5.6$ points (Table~\ref{tab:live_masked}, last two rows). The drop in $G_{\mathrm{ckpt}}$ from $8.22$ to $3.25$ points accounts for $89\%$ of the reuse gain (Eq.~\ref{eq:orthgap}).

Both policies can trim at existing checkpoints under the same admission rules. Fork capture raises the mean trim count from $97$ to $967$ per run. Uncached prefill falls from $9.96$ to $7.68$ million tokens and mean wall time from $1{,}412$ to $1{,}201\,\mathrm{s}$. \sys{} lowers p95 by $10\text{--}23\%$ over capped TTL pinning and FlashStates. Mean rewards span $0.523\text{--}0.531$.

\section{Cache Capacity and Session Admission}
\label{app:offload}

We replay $200$ sessions per batch with $64$ clients and no tool waits. Unless noted otherwise, we use Qwen3.5-4B at $0.5$ GPU memory utilization and development Seed~75.

\paragraph{Host KV offloading.}
On OpenHands, increasing vLLM's host KV cache from $0$ to $48\,\mathrm{GiB}$ cuts makespan by $66\%$, from $3{,}063$ to $1{,}042\,\mathrm{s}$. The \sys{} cache with the tuned $36$-session window finishes in $890\,\mathrm{s}$ with all cached state on the GPU (Table~\ref{tab:host_kv}). Against the $48\,\mathrm{GiB}$ host-offloading baseline, this reduces makespan by $14.6\%$ on OpenHands and $5.4\%$ on SWE-agent.

\begin{table}[!ht]
\caption{\textbf{The GPU-only tuned window outperforms up to $48\,\mathrm{GiB}$ of host KV offloading on both workloads.} The uncapped baseline prioritizes older sessions and uses vLLM's native offloading when host storage is enabled.}
\label{tab:host_kv}
\centering
\small
\setlength{\tabcolsep}{4pt}
\renewcommand{\arraystretch}{1.05}
\begin{tabular*}{\linewidth}{@{\extracolsep{\fill}}lrrr@{}}
\toprule
Cache and admission policy & Host KV (GiB) & OpenHands (s) & SWE-agent (s) \\
\midrule
Block-aligned cache, uncapped & 0 & 3,063 & 2,663 \\
 & 8 & 2,844 & 2,544 \\
 & 16 & 1,847 & 2,405 \\
 & 48 & 1,042 & 2,259 \\
\midrule
\textbf{\sys{} (tuned static window)} & 0 & \textbf{890} & \textbf{2,137} \\
\bottomrule
\end{tabular*}
\end{table}

\paragraph{Eviction order and session limits.}
We replace LRU with Marconi's eviction score~\citep{pan2025marconi}, which combines recency with FLOP savings per byte, varying the FLOP-savings weight over $\{0.5,1,2\}$. On OpenHands, the best setting takes $3{,}792\,\mathrm{s}$ on Qwen3.5-4B and $6{,}107\,\mathrm{s}$ on Nemotron-H 9B ($0.6$ GPU memory utilization), compared with $3{,}764$ and $5{,}953\,\mathrm{s}$ under matched LRU without session-age priority; all settings finish within $4\%$ of their matched LRU runs.

With TTL pinning held fixed on Qwen3.5-4B OpenHands, changing only the session limit cuts mean makespan by $63.5\%$. Capping admission at $36$ sessions raises hybrid reuse from $63.3\%$ to $94.2\%$, while mean uncached prefill falls from $38.68$ to $6.08$ million tokens and makespan drops from $2{,}577$ to $939\,\mathrm{s}$ (Seeds~90, 91, and~98).

\paragraph{SGLang.}
We replay the OpenHands batch in Table~\ref{tab:host_kv} on SGLang~0.5.22~\citep{zheng2024sglang} with mixed chunked prefill. Both engines allocate about $30\,\mathrm{GiB}$ of GPU cache. Across recurrent-to-KV memory ratios of $0.5$, $0.9$, and $2.0$, SGLang takes $3{,}693\text{--}3{,}941\,\mathrm{s}$, close to uncapped vLLM with LRU ($3{,}764\,\mathrm{s}$). The GPU-only tuned window achieves a $4.1\text{--}4.4\times$ speedup over these SGLang configurations and $4.3\times$ over the best Marconi eviction setting on this batch.

\section{Numerical Fidelity of Checkpoint Reuse}
\label{app:fidelity}

For each model, we construct $132$ probes from consecutive turns in six SWE-agent sessions. After processing one turn, we take the shared prefix of the next prompt and up to $50$ tokens beyond the first divergence, then feed each configuration the same $32$-token continuation. This teacher-forced comparison covers $4{,}224$ full-vocabulary distributions per model and configuration.

\begin{table}[!ht]
\caption{\textbf{Checkpoint reuse preserves the reference's top prediction at 99.48--99.60\% of positions.} We compute $D_{\mathrm{KL}}(P_{\mathrm{ref}}\Vert P)$ against the reference with prefix caching disabled. Matches count positions with the same top-ranked token as the reference.}
\label{tab:checkpoint_fidelity}
\centering
\small
\setlength{\tabcolsep}{3pt}
\renewcommand{\arraystretch}{1.05}
\begin{tabular*}{\linewidth}{@{\extracolsep{\fill}}llrrrr@{}}
\toprule
Model & Checkpoint policy & Mean KL & p99 KL & Matches & Top-1 agreement \\
\midrule
Qwen3.5-4B & Block-aligned GDN & 0.00171 & 0.01736 & 4,203 & 99.50\% \\
 & \sys{} (fused export) & 0.00104 & 0.01745 & 4,202 & 99.48\% \\
\midrule
Nemotron-H 9B & Chunk-end Mamba-2 & 0.00022 & 0.00231 & 4,207 & 99.60\% \\
 & \sys{} (tail checkpoint) & 0.00023 & 0.00252 & 4,207 & 99.60\% \\
\bottomrule
\end{tabular*}
\end{table}

Top-1 match counts differ by one on Qwen3.5-4B and are identical on Nemotron-H 9B (Table~\ref{tab:checkpoint_fidelity}). Repeating the uncached run gives zero KL divergence and total variation at every position. All $29$ unit test suites passed, including checks of page accounting, suffix trimming, and admission under pressure.

\end{document}